\documentclass[11pt,a4paper]{article}
\usepackage[margin=2.5cm]{geometry}
\usepackage[utf8]{inputenc}
\usepackage[T1]{fontenc}
\usepackage{lmodern}
\usepackage{microtype}
\usepackage{amsmath,amssymb,amsfonts}
\usepackage{textcomp}
\usepackage[table]{xcolor}
\usepackage{graphicx}
\usepackage{array,booktabs,multirow,longtable,tabularx}
\usepackage{adjustbox,placeins,nicefrac}
\usepackage{tcolorbox}
\tcbuselibrary{skins,breakable}
\usepackage{setspace}
\usepackage[font=small,labelfont=bf,labelsep=period]{caption}
\usepackage{cite}
\usepackage{xurl}
\usepackage[hidelinks]{hyperref}
\newcommand{\citep}[1]{\cite{#1}}
\newcommand{\keywords}[1]{\par\medskip\noindent\textbf{Keywords:} #1\par}

\definecolor{lancetblue}{RGB}{0,83,145}
\definecolor{lancetlightblue}{RGB}{220,235,248}
\definecolor{fillgray}{RGB}{130,130,130}
\renewenvironment{abstract}{\par\smallskip\noindent\textbf{Abstract}\par\small\noindent}{\par\medskip}
\newcommand{\capFigHawkesFramework}{\textbf{Overview of the directed Granger-causal network estimation framework based on multivariate Hawkes processes.}  \textbf{a} Individual-level longitudinal disease event sequences represented as ordered clinical trajectories in continuous time. Each row corresponds to an individual, and circles indicate CMD (or RISK) event occurrences at specific ages.  \textbf{b} Multivariate Hawkes process model used to estimate temporal excitation kernels between diseases. The estimated kernels quantify how the occurrence of one disease modifies the future hazard of another disease over time, capturing both short- and long-term progression dynamics.  \textbf{c} Directed Granger-causal disease network derived from the estimated excitation structure under the interpretation of Granger causality. Nodes represent diseases and directed edges correspond to non-zero excitation kernels, indicating predictive disease-to-disease relationships after jointly accounting for the histories of all other diseases. Coloured arrows correspond to the three excitation kernels illustrated in panel b, while arrow thickness indicates the estimated strength. Grey edges represent additional inferred connections and are shown for graphical completeness only. All information depicted in this figure is schematic and does not represent true values reported in this study. \\
  Abbreviations: CMD, cardiometabolic disease; RISK, risk-factor event type; CKD3, chronic kidney disease stage 3; CKD4, chronic kidney disease stage 4; CKD5, chronic kidney disease stage 5; DCM, dilated cardiomyopathy; DYS, dyslipidaemia; HF, heart failure; HTN, hypertension; IHD, ischaemic heart disease.}
\newcommand{\capFigCohortOverview}{\textbf{Overview of the study cohorts and analysis workflow}. The primary Danish cohort was used for the baseline CMD-based analysis and for the risk-factor-adjusted analysis. The UK Biobank cohort served as an external replication dataset. The extended Danish cohort included both CMD and RISK events and was analysed using the risk-factor-adjusted framework. Boxes report the number of event types, cohort size, sex distribution (number (\%) of women), events per individual (median (range)), age at first event (mean (SD), years), and network density (non-zero directed edges among the 841 CMD-to-CMD pairs). CMD, cardiometabolic disease; RISK, risk-factor event type.}
\newcommand{\capFigNetworkStep}{\textbf{Baseline directed Granger-causal disease network among 29 cardiometabolic diseases (primary Danish cohort, CMD events).} The directed graph is split by edge strength at the 75\textsuperscript{th} percentile (strength 0.07) only for graphical reasons.  \textbf{a} Weak connections (below threshold; 521 edges);  \textbf{b} strong connections (above threshold; 174 edges). Self-loops denote self-excitation. Node size is proportional to weighted in-degree centrality; edge width reflects excitation strength. Node colour denotes the ICD-10 chapter of the disease definition: purple, Chapter~IX (diseases of the circulatory system, codes I); pink, Chapter~IV (endocrine, nutritional and metabolic diseases, codes E); yellow, Chapter~XIV (diseases of the genitourinary system, codes N). For readability, two labels are abbreviated: Pacemaker refers to atrioventricular and left bundle-branch block \& pacemaker; Chronic kidney disease stage 3/4/5 refers to renal function - CKD stage 3, 4, and 5, respectively. The full $29{\times}29$ excitation matrix is provided in Fig~A in S1 Appendix. CKD, chronic kidney disease; CMD, cardiometabolic disease; ICD-10, International Classification of Diseases, 10th revision.}
\newcommand{\capTabTopStep}{Ten strongest directed Granger-causal relationships in the baseline network (primary Danish cohort, CMD events). Excitation strength is the integrated excitation kernel.  CKD, chronic kidney disease; CMD, cardiometabolic disease.}
\newcommand{\capFigStepIf}{\textbf{Excitation kernels for the six strongest directed disease-to-disease relationships excluding self-excitation edges (primary Danish cohort, CMD events).} Each panel shows the estimated excitation kernel as a function of lag $\tau$ (months), representing the instantaneous increase in the hazard of disease $B$ at time $\tau$ after an occurrence of disease $A$. The shaded area indicates the excitation profile over the 120-month lag window; the dashed horizontal line at zero marks the baseline (no excitation). Panel titles report the directed relationship and the integrated excitation strength; the first five relationships also appear in Table~\ref{tab:top10-step1}. \textbf{a}, dilated cardiomyopathy $\to$ heart failure; \textbf{b}, CKD stage 4 $\to$ CKD stage 5; \textbf{c}, CKD stage 3 $\to$ CKD stage 4; \textbf{d}, dyslipidaemia $\to$ ischaemic heart disease; \textbf{e}, CKD stage 5 $\to$ end-stage renal disease; \textbf{f}, hypertension $\to$ ischaemic heart disease. CKD, chronic kidney disease; CMD, cardiometabolic disease.}
\newcommand{\capTabRiskToMainStrength}{Ten strongest directed relationships from risk-factor event types to cardiometabolic diseases in the risk-factor-adjusted network (primary Danish cohort, 67-event model with 29 CMD and 38 RISK event types). Strength is the integrated excitation kernel. CKD, chronic kidney disease; CMD, cardiometabolic disease; RISK, risk-factor event type.}
\newcommand{\capFigDiffStepStep}{\textbf{Change in disease-to-disease Granger-causal edge strengths after risk-factor adjustment (risk-factor-adjusted minus baseline)}. Each cell shows the change in excitation strength for the corresponding directed pair (CMD-to-CMD submatrix) after inclusion of 38 risk-factor event types. Negative values (blue) indicate attenuation in the risk-factor-adjusted network; positive values (red) indicate strengthening of the risk-factor-adjusted network. Rows, source diseases; columns, target diseases. The colour bar gives the difference in excitation strength. CMD, cardiometabolic disease.}
\newcommand{\capTabCrossCountry}{Directed disease relationships appearing within the top 5\% of excitation strength (the 42 strongest of 841 directed pairs) in both the primary Danish cohort and UK Biobank (baseline networks, CMD events). Values are integrated excitation kernels (strength). Rows ordered by Danish estimate. CKD, chronic kidney disease; CMD, cardiometabolic disease; DNPR, Danish National Patient Register.}
\newcommand{\capTabSexStratifiedDanish}{Ten strongest directed Granger-causal relationships in the sex-stratified baseline networks (primary Danish cohort, CMD events). Strength is the integrated excitation kernel. CKD, chronic kidney disease; CMD, cardiometabolic disease.}
\newcommand{\capFigDiffStratificationSex}{\textbf{Sex-stratified network difference in the primary Danish cohort with CMD events (men minus women).} Each cell shows the difference in excitation strength for the corresponding directed pair. Positive values (red) indicate stronger excitation in men; negative values (blue) indicate stronger excitation in women. Rows, source diseases; columns, target diseases. The colour bar gives the difference in excitation strength. CMD, cardiometabolic disease.}

\begin{document}

\title{Mapping relationships in cardiometabolic disease progression through directed networks: Insights from nationwide longitudinal health records}
\author{Nicole Fontana\textsuperscript{1,2}, Amalie Dahl Haue\textsuperscript{3,4}\\
Emanuele Di Angelantonio\textsuperscript{2,5--9}, Piercesare Secchi\textsuperscript{1}\\
S{\o}ren Brunak\textsuperscript{3,10}, Francesca Ieva\textsuperscript{1,2}}
\date{}

\makeatletter
\begin{center}
{\Large\bfseries \@title\par}
\vspace{8pt}
{\normalsize \@author\par}
\end{center}
\makeatother

\begin{spacing}{1}
\fontsize{8}{9.5}\selectfont
\begin{flushleft}
\textsuperscript{1}MOX, Department of Mathematics, Politecnico di Milano, Milan, Italy;\\
\textsuperscript{2}Human Technopole, Milan, Italy;\\
\textsuperscript{3}Department of Public Health, Section for Health Data Science and AI, University of Copenhagen, Copenhagen, Denmark;\\
\textsuperscript{4}The Heart Center, Rigshospitalet, Copenhagen, Denmark;\\
\textsuperscript{5}British Heart Foundation Cardiovascular Epidemiology Unit, Department of Public Health and Primary Care, University of Cambridge, Papworth Road, Cambridge Biomedical Campus, Cambridge CB2 0BB, UK;\\
\textsuperscript{6}Victor Phillip Dahdaleh Heart and Lung Research Institute, University of Cambridge, Papworth Road, Cambridge Biomedical Campus, Cambridge CB2 0BB, UK;\\
\textsuperscript{7}National Institute for Health and Care Research Blood and Transplant Research Unit in Donor Health and Behaviour, University of Cambridge, Cambridge, UK;\\
\textsuperscript{8}BHF Centre of Research Excellence, School of Clinical Medicine, University of Cambridge, Addenbrooke's Hospital, Cambridge, UK;\\
\textsuperscript{9}Health Data Research UK Cambridge, Wellcome Genome Campus and University of Cambridge, Cambridge, UK;\\
\textsuperscript{10}Novo Nordisk Foundation Center for Protein Research, University of Copenhagen, Copenhagen, Denmark.\\
\end{flushleft}
\end{spacing}

\begin{abstract}

Cardiometabolic multimorbidity is inherently dynamic, yet how these diseases unfold and influence one another remains poorly understood, because disease networks rely on static, undirected associations that obscure direction and timing. We analysed nationwide hospital records of 503,392 individuals in Denmark with at least three cardiometabolic disease events between ages 40 and 80 years. We modelled each individual's disease history in continuous time with multivariate Hawkes processes, estimating how previous diagnoses were associated with the rate of subsequent events, and summarised these predictive (Granger-causal) relationships as a directed comorbidity network. We repeated the analysis after adding 38 recorded risk factors, in a broader Danish cohort of 1,141,292 individuals, separately in women and men, and in 75,176 UK Biobank participants. We assessed changes in relationship strengths and agreement between networks. The inferred nationwide comorbidity network contained 695 of 841 possible directed relationships and was dominated by a few strong heart-kidney pathways. Chronic kidney disease stages were the main upstream diseases, and ischaemic heart disease and heart failure the main points of convergence. Adding recorded risk factors weakened selected relationships while largely preserving the network, which was nearly identical in the broader Danish cohort (Pearson r = 0.996). Relationship strengths correlated between Denmark and the UK Biobank (Pearson r = 0.74), and nine of the ten strongest relationships were shared between women and men. Joint modelling of longitudinal health records can identify temporally ordered disease relationships that persist across analyses and populations, helping researchers prioritise candidate progression pathways for causal and mechanistic investigation.
\end{abstract}

{\small\keywords{Directed disease networks; Temporal multimorbidity; Cardiorenal disease progression; Granger causality; Continuous-time point processes; Population-scale health data}}

\clearpage
\section{Introduction}
Cardiovascular, cerebrovascular, renal, and metabolic diseases, collectively referred to here as cardiometabolic diseases, account for nearly 19 million deaths annually and are a leading driver of multimorbidity in ageing populations worldwide~\citep{global2025global}. 
These conditions rarely occur in isolation: the presence of one cardiometabolic disease substantially increases the risk of others, giving rise to co-existing chronic disease patterns that challenge single-disease approaches to clinical management and prevention~\citep{marassi2023,habteasres2024}. Multimorbidity is associated with worse clinical outcomes, higher healthcare utilisation, and more complex care pathways, placing substantial strain on healthcare systems.  Despite their burden, the temporal relationships through which cardiometabolic diseases develop, interact, and potentially influence one another remain poorly characterised. Understanding these relationships is essential to inform prevention, earlier diagnosis, and more integrated management strategies~\citep{pearson2019multimorbidity, zhu2025half, ferris2025temporal}.

Previous large-scale analyses of electronic health records have characterised multimorbidity using network-based approaches that represent diseases as nodes connected by measures of co-occurrence or statistical association, such as odds ratios, relative risk, correlation coefficients, or other pairwise association metrics~\citep{glicksberg2016, kim2016, jiang2018, monchka2022}.These frameworks, including recent applications to large population cohorts~\citep{kuan2023identifying, kivimaki2022body, dervic2025comorbidity}, have provided important insights into the burden and distribution of multimorbidity. However, they generally identify undirected networks based on symmetric association measures, limiting their ability to distinguish direct from indirect relationships, capture the temporal ordering of disease onset, or account for shared risk factors. 

A separate line of work has sought to recover directionality by incorporating temporal ordering directly, extending association-based measures to construct directed disease trajectories or graphs~\citep{jensen2014, siggaard2020disease, hong2021, fotouhi2018, haue2022temporal}. Although these approaches capture diagnosis ordering across the life course, directionality is inferred from temporal sequence rather than from a joint model of disease interactions. Other frameworks have instead used richer longitudinal models, including graph-based and linear mixed-effect frameworks, to study disease progression from patient histories~\citep{VargasFernandez2026Network, zhao2023comorbidity}, but generally estimate undirected associations, limiting their ability to distinguish direct from indirect disease interactions and to represent complex many-to-many dependencies over time. Alternative approaches based on Hawkes processes and diffusion models have been proposed to capture disease interactions directly in continuous time~\citep{choi2015, qian2020}. However, these methods are often developed for predictive applications or applied to relatively small cohorts, and typically lack an explicit causal interpretation grounded in a formal framework. 
Consequently, their ability to identify direct disease-to-disease relationships and disentangle them from associations driven by shared risk factors remains limited~\mbox{\citep{gong2025}}. These limitations motivate joint modelling of disease histories and recorded risk factors to assess how the estimated disease-to-disease relationships change.

To address these limitations, we developed a framework to estimate directed disease-to-disease relationships from longitudinal clinical event data while accounting for their timing and the histories of other modelled conditions. Our approach leverages regularised Hawkes point process models~\mbox{\citep{xu2016}} with a Granger causality-based interpretation to identify directed relationships between conditions and reconstruct a disease-to-disease network at the population level. In contrast to previous work that primarily describes temporal ordering of diagnoses, this framework models diseases jointly in continuous time, allowing directed relationships to be estimated conditional on the histories of the other modelled conditions. This approach moves beyond co-occurrence and discrete transition models towards a more detailed, time-resolved representation of disease progression.

We applied this framework to nationwide electronic health records from the Danish National Patient Register (DNPR), covering more than 8 million individuals over 25 years, with independent replication in the UK Biobank. We aimed to estimate a directed network of cardiometabolic diseases using population-wide longitudinal data and to assess the impact of risk-factor adjustment on inferred disease associations. We found a densely connected cardiorenal network in which chronic kidney disease stages acted as upstream nodes and ischaemic heart disease and heart failure as points of convergence. Most dominant pathways persisted after adjustment for recorded risk factors and were reproduced in the UK Biobank and in women and men. By integrating Granger-causal network discovery with large-scale clinical data, this work moves beyond descriptive multimorbidity networks towards a more interpretable representation of disease progression, providing a framework for prioritising candidate progression pathways for subsequent causal and interventional investigation. 

\section{Methods}
\subsection{Study design and data sources}
\label{sec:data}
We conducted a population-based longitudinal study using linked electronic health records from the DNPR, which includes nationwide inpatient, outpatient, and emergency hospital contacts in Denmark, with mandatory reporting since 1995 and near-complete population coverage without demographic or specialty limitations~\citep{lynge2011,schmidt2015}. Diagnoses were recorded according to the International Classification of Diseases version-10 codes (ICD-10), and procedures according to the Nordic Medico-Statistical Committee (NOMESCO) classification. To evaluate generalisability and assess cross-population reproducibility, we replicated the analysis in UK~Biobank, a prospective cohort of approximately 500,000 participants linked to inpatient hospital records with ICD-10 diagnoses and procedure codes from the Office of Population Censuses and Surveys Classification of Interventions and Procedures, version 4 (OPCS-4)~\citep{sudlow2015}. For both cohorts, analyses were restricted to hospital contacts between Jan~1, 1995, and Dec~31, 2019, and to events occurring between ages 40 and 80 years. Individuals who died or emigrated during follow-up were censored at death or last registered contact.

\subsection{Disease event definitions and cohort construction}
\label{sec:disease-def}
We defined 29 cardiometabolic (CMD) disease categories and 38 risk-factor (RISK) categories using diagnosis and procedure codes (Table~A in S1 Appendix). CMD events included cardiovascular diseases (ischaemic heart disease, heart failure, arrhythmias, valvular disorders, dilated cardiomyopathy), cerebrovascular diseases (ischaemic and haemorrhagic stroke), renal conditions (acute kidney injury, chronic kidney disease (CKD) stages 3-5, end-stage renal disease), and metabolic and vascular conditions (diabetes, peripheral vascular disease). RISK events included metabolic precursors, lifestyle-related conditions, and comorbidities commonly co-occurring with cardiometabolic disease. Event types were assigned to one of three recording rules according to their clinical definition: first recorded diagnosis for chronic conditions; hospitalisations with the condition as the main diagnosis for chronic re-exacerbating conditions; and all occurrences for episodic acute events. Full code lists and categorisation rules are provided in Table~A in S1 Appendix.

For each patient, we constructed a temporally ordered sequence of qualifying events occurring between ages 40 and 80 years, recording disease type and age in months. Age, rather than calendar time, was used as the process clock to compare disease dynamics across birth cohorts on a common biological timescale. 

Two DNPR cohorts were derived. The primary cohort included individuals with at least three CMD events (not necessarily of different types), ensuring sufficient event density for model estimation. The extended cohort used a less restrictive criterion of at least three CMD or RISK events, thereby including individuals with fewer CMD diagnoses but recorded risk-factor events and broadening the analytic cohort. A UK Biobank replication cohort was constructed using the same CMD definitions and the same inclusion criterion of at least three CMD events.

\subsection{Directed Granger-causal network estimation}
\begin{figure}[!htbp]
  \centering
  \includegraphics[width=\linewidth]{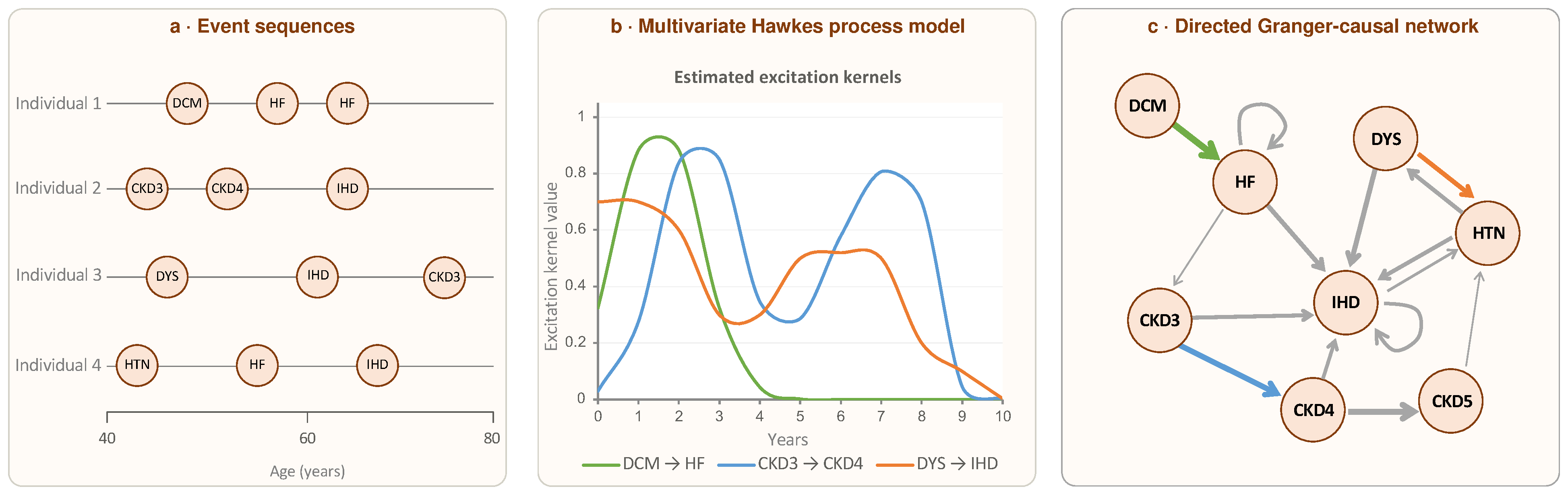}
  \caption[]{\capFigHawkesFramework}
  \label{fig:hawkes-framework}
\end{figure}

We estimated directed disease-to-disease networks from longitudinal clinical event sequences using multivariate Hawkes processes interpreted through a Granger causality framework. Hawkes processes are continuous-time point processes in which previous events modify the instantaneous hazard of future events through temporal excitation functions. Starting from individual-level event sequences (Figure~\ref{fig:hawkes-framework}a), the model jointly estimates the expected instantaneous rate of each disease as the sum of a baseline incidence and disease-to-disease excitation terms learned from the event histories of the entire study population. These excitation kernels (Figure~\ref{fig:hawkes-framework}b) represent temporal interaction functions that quantify how the occurrence of one condition modifies the future risk of another (or itself) over time. 
\FloatBarrier

Excitation functions were parameterised as weighted sums of Gaussian basis functions ($L = 10$ basis functions centred at landmarks placed more densely at short lags, with bandwidth $w = 12$ months; Note~1 in S1 Appendix) over a prespecified lag window from 1 day to 10 years after each event, enabling detection of short, medium, and long-term progression pathways. Parameters were estimated by penalised maximum likelihood with sparse-group lasso regularisation~\citep{xu2016}, with hyperparameters selected by grid search on a held-out partition of the primary Danish cohort using the Bayesian Information Criterion (Table~B in S1 Appendix). Simulation studies assessing structural and parameter recovery are reported in Note~2 in S1 Appendix and Tables~C and D in S1 Appendix. Within this framework, directional relationships between diseases are interpreted in terms of Granger causality~\citep{eichler2017}: disease $A$ is said to Granger-cause disease $B$ if the history of $A$ improves the prediction of future events of $B$ beyond what is explained by the histories of all other diseases. A non-zero excitation kernel, therefore, defines a directed edge, whereas a zero kernel indicates no directed Granger-causal relationship. Because Granger causality reflects predictive, temporally ordered association rather than counterfactual causation, we use it here as a principled basis for edge selection rather than as evidence of an interventional causal mechanism; accordingly, causal terminology throughout this manuscript refers specifically to Granger-causal relationships. Because all disease event types are modelled jointly, each edge is conditional on the histories of the other modelled event types. Shared upstream factors that are not recorded in the event sequences can still give rise to apparent edges; the effect of adding 38 recorded risk-factor event types to the histories was therefore examined as a separate analysis (see below). The estimated interactions are summarised into a directed network by integrating the estimated excitation kernels of each pair of diseases over time (Figure~\ref{fig:hawkes-framework}c). Full model details are provided in Note~1 in S1 Appendix. The strength of the Granger-causal interpretation therefore depends on the extent to which relevant common causes are captured in the event sequences.

\subsection{Comparative network analyses}
As the main analysis, we estimated a baseline 29$\times$29 directed Granger-causal network from the primary Danish cohort using only CMD events as input. Disease centrality was summarised using weighted in-degree and out-degree, defined as the sums of incoming and outgoing edge strengths for each disease, respectively. To evaluate the influence of recorded shared risk factors, we re-estimated the network after adding 38 risk-factor event types to the input sequences (67 event types in total: 29 CMD and 38 RISK; the risk-factor-adjusted model) and extracted the CMD-to-CMD submatrix to quantify changes in apparent disease-to-disease excitation strengths. This adjustment is limited to the recorded risk-factor events and does not amount to complete control of confounding. To assess whether the inferred network was robust to changes in cohort definition, we repeated the risk-factor-adjusted analysis in the extended cohort. All three analyses used identical model configurations and regularisation parameters to allow comparison of the estimated network. Sex-stratified analyses were conducted by re-estimating the baseline model separately in men and women. To evaluate cross-population reproducibility, the same baseline model specification, with the same hyperparameters applied without re-tuning (Note~1 in S1 Appendix), was applied to the UK Biobank replication cohort.

\subsection{Statistics and Reproducibility}
For each CMD-to-CMD pairwise comparison (baseline versus risk-factor-adjusted, primary versus extended cohort, and men versus women), we computed element-wise differences in edge strength across all 29$\times$29 (841) directed disease pairs. Pairs with absolute differences exceeding the empirical 95th percentile of the non-zero absolute differences were classified as substantially altered, and Wilcoxon signed-rank tests on the 841 element-wise differences assessed systematic directional shifts. Agreement between the compared matrices was summarised with the Pearson correlation of edge strengths. For the risk-factor-adjusted comparison, we identified risk factors most strongly associated with both diseases in each substantially altered pair (shared risk-factor attribution score, Note~1 in S1 Appendix) and compared this per-pair exposure summary between substantially altered and unaltered pairs with a Wilcoxon rank-sum test, to test whether changes reflected attenuation attributable to shared upstream risk factors rather than estimation variability. Cross-population reproducibility was quantified using Pearson correlation of edge strengths across all 841 directed disease pairs and the Jaccard index of the two top-5\% edge sets (the 42 strongest edges in each network).

All statistical tests were two-sided, with statistical significance assessed at an $\alpha$ level of 0.05. Signed-rank tests were applied to the 841 element-wise differences of each comparison; because pairs with zero difference (directed pairs absent from both compared networks) are excluded by the test, the effective sample sizes were 799 (baseline versus risk-factor-adjusted), 796 (primary versus extended cohort) and 804 (men versus women). The rank-sum test compared 40 substantially altered with 801 unaltered pairs. Reproducibility was assessed by re-estimating the network under a broader cohort definition and in the independent UK Biobank cohort with the same model configuration and hyperparameters; cohort sizes are reported in Results and Figure~\ref{fig:cohort_overview}.

All statistical analyses were performed in R (version~4.3.1) and MATLAB~2023a (Hawkes-Process-Toolkit~\citep{xu2016}). 

\subsection{Ethics and reporting}
This study was approved by the Danish Health Data Authority (FSEID-00003092 and FSEID00004491) and the Danish Data Protection Agency (SUND-2017-57), and is registered under the General Data Protection Regulation record of processing activities (ref: 514-0255/18-3000). Ethical approval and informed consent are not required for registry-based studies in Denmark. UK Biobank data were accessed under application number 102297, in compliance with UK Biobank terms of access. UK Biobank has ethical approval from the North West Multi-centre Research Ethics Committee, and all participants provided written informed consent. Both datasets contained pseudonymised records; no attempt was made to re-identify individuals.

This study is reported in accordance with the Strengthening the Reporting of Observational Studies in Epidemiology (STROBE) statement.

\section{Results}
\subsection{Study population}
\begin{figure}[!htbp]
  \centering
  \includegraphics[width=\linewidth]{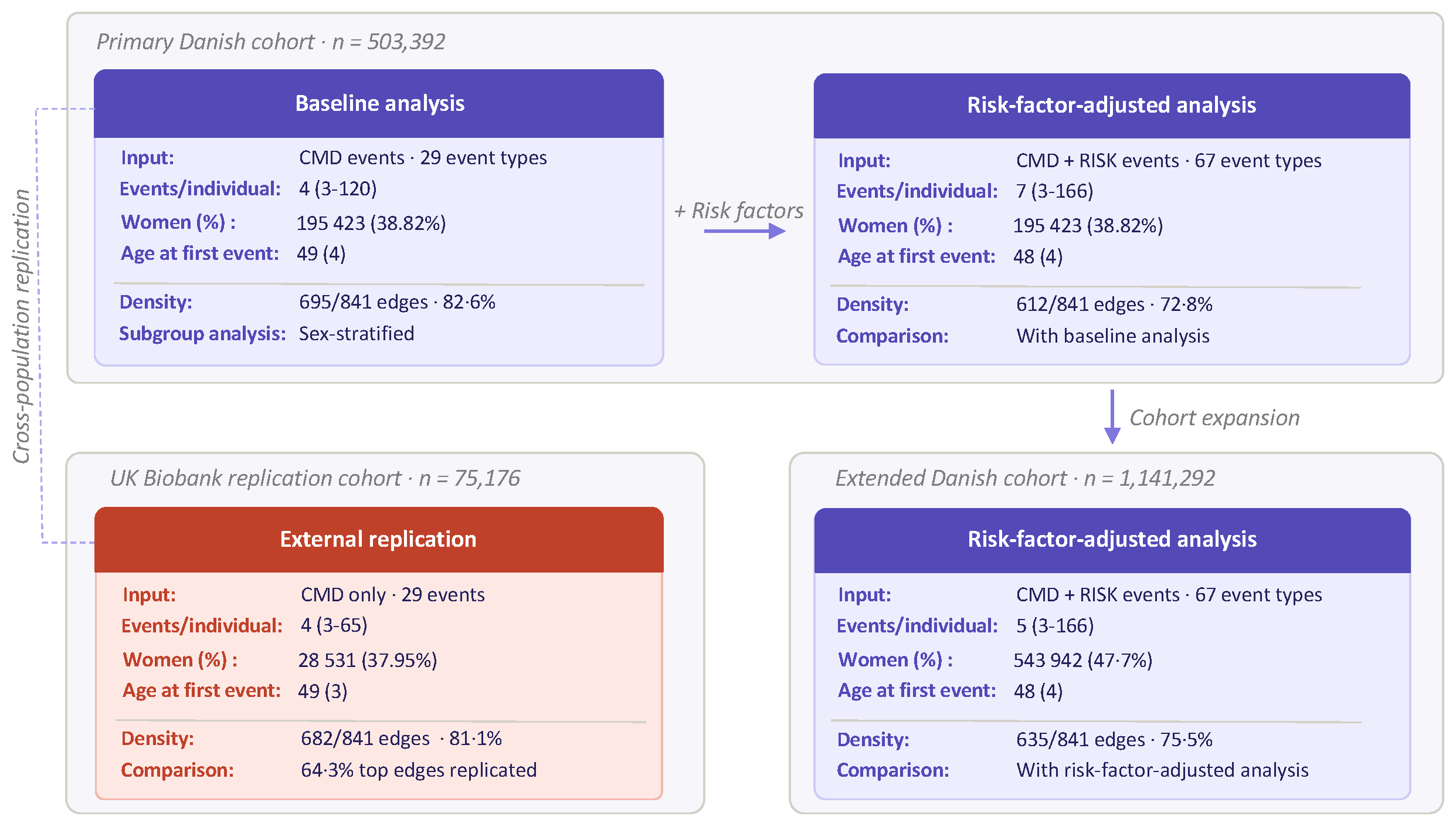}
  \caption[]{\capFigCohortOverview}
  \label{fig:cohort_overview}
\end{figure}

The primary DNPR cardiometabolic cohort included 503,392 individuals with at least three cardiometabolic disease events between ages 40 and 80 years during the calendar period 1995-2019 (Figure~\ref{fig:cohort_overview}). Mean age at first event was 49 years (standard deviation, SD 4), and 195,423 (38.8\%) individuals were female. Individuals had a mean of 5.82 cardiometabolic events (median 4, range 3-120), and a mean of 9.34 cardiometabolic and risk events (median 7, range 3-166). Disease prevalences are reported in Table~E in S1 Appendix. The extended DNPR and RISK cohort included 1,141,292 individuals with at least three events of any type (median 5, range 3-166), representing a broader population, with a higher proportion of women (47.7\%) than in the primary cohort. The UK Biobank replication cohort comprised 75,176 individuals with at least three cardiometabolic disease events (median 4, range 3-65; 28,531 (37.95\%) women; mean age at first event 49 years (SD 3)) (Figure~\ref{fig:cohort_overview}).

\FloatBarrier

\subsection{Directed cardiometabolic disease progression network}
\begin{figure}[!htbp]
  \centering
  \includegraphics[width=\linewidth]{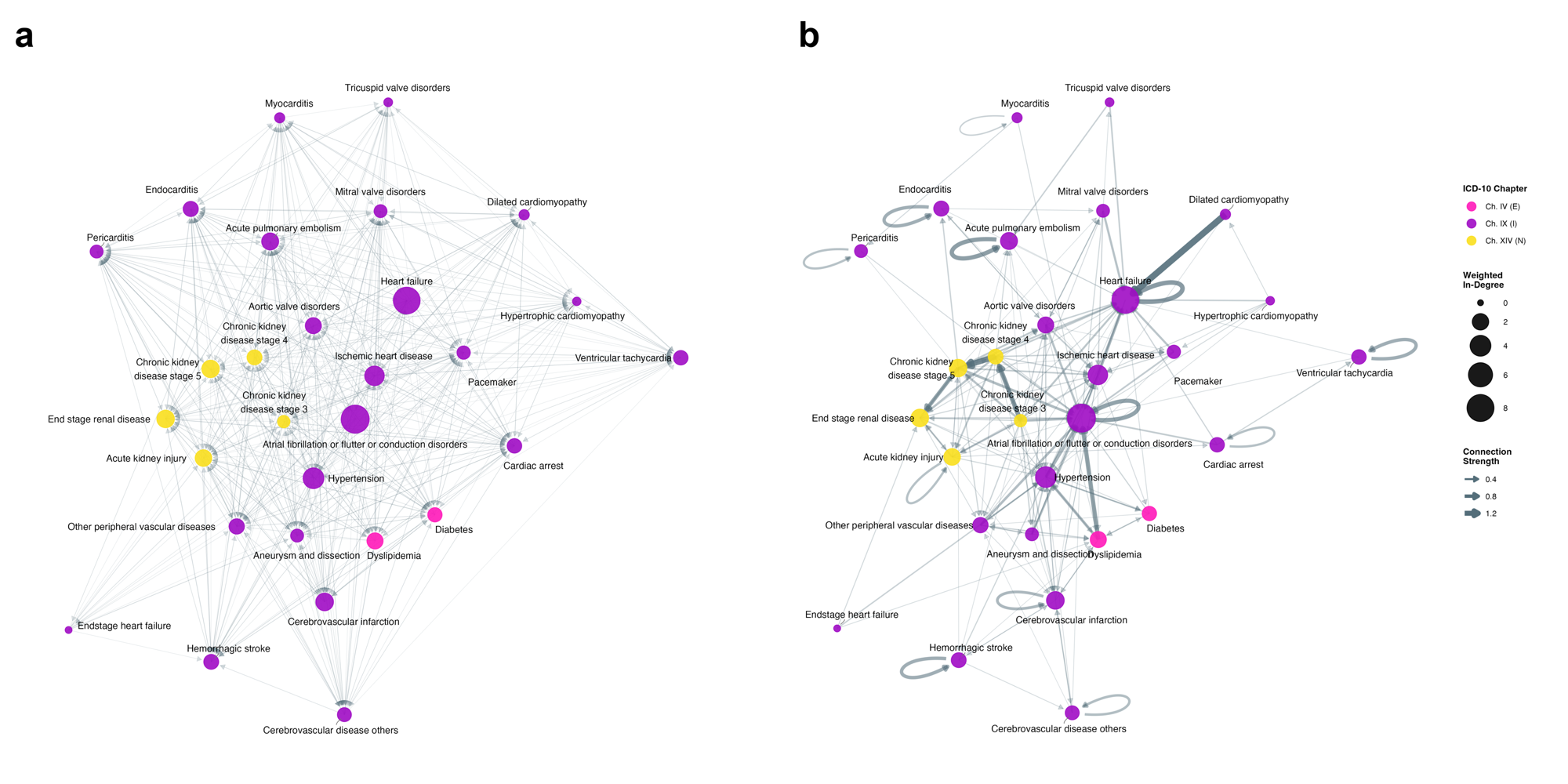}
  \caption[]{\capFigNetworkStep}
  \label{fig:network-step1}
\end{figure}

In the baseline analysis, sequences included only the 29 CMD event types, giving a 29$\times$29 matrix of directed edge strengths. The baseline disease network estimated from the primary Danish cohort had 695 directed edges out of 841 possible disease-to-disease pairs, including self-excitation(density 82.6\%). Most inferred connections were weak with strength less than 0.1, while a small number of high-strength edges dominated the network, consistent with the biological expectation of a few dominant disease progression pathways amid many weaker associations (Figure~\mbox{\ref{fig:network-step1}}).
\FloatBarrier
The ten strongest directed edges (Table~\ref{tab:top10-step1}) captured clinically established progression pathways, including dilated cardiomyopathy to heart failure, the CKD progression cascade, self-excitation (excitation of a disease by its own earlier occurrences) of heart failure, acute pulmonary embolism, and ischaemic heart disease, and dyslipidaemia to ischaemic heart disease. These inferred relationships are consistent with established cardiometabolic pathways described in previous literature (Table~F in S1 Appendix).
\begin{table}[ht]
\singlespacing
  \centering
  \caption[]{\capTabTopStep}
  \label{tab:top10-step1}
  \small
\begin{tabular}{c l c}
    \toprule
    Rank & Directed relationship & Strength \\
    \midrule
    1 & Dilated cardiomyopathy $\to$ Heart failure & 1.58 \\
    2 & Renal Function - CKD Stage 4 $\to$ Renal Function - CKD Stage 5 & 1.37 \\
    3 & Heart failure $\to$ Heart failure & 1.10 \\
    4 & Renal Function - CKD Stage 3 $\to$ Renal Function - CKD Stage 4 & 1.09 \\
    5 & Acute pulmonary embolism $\to$ Acute pulmonary embolism & 1.03 \\
    6 & Dyslipidaemia $\to$ Ischaemic heart disease & 1.02 \\
    7 & Ischaemic heart disease $\to$ Ischaemic heart disease & 0.98 \\
    8 & Renal Function - CKD Stage 5 $\to$ End stage renal disease & 0.94\\
    9 & Haemorrhagic stroke $\to$ Haemorrhagic stroke & 0.81 \\
    10 & Ventricular tachycardia $\to$ Ventricular tachycardia & 0.80 \\
    \bottomrule
  \end{tabular}
\end{table}
\FloatBarrier

Ischaemic heart disease had the highest weighted in-degree, followed by heart failure and hypertension, indicating major convergence points for cardiometabolic progression. In contrast, CKD stages had the highest out-degree, indicating strong outgoing predictive relationships with multiple renal and cardiovascular endpoints. Full weighted in- and out-degree statistics are provided in Table~G in S1 Appendix.

\begin{figure}[!htbp]
  \centering
  \includegraphics[width=\linewidth]{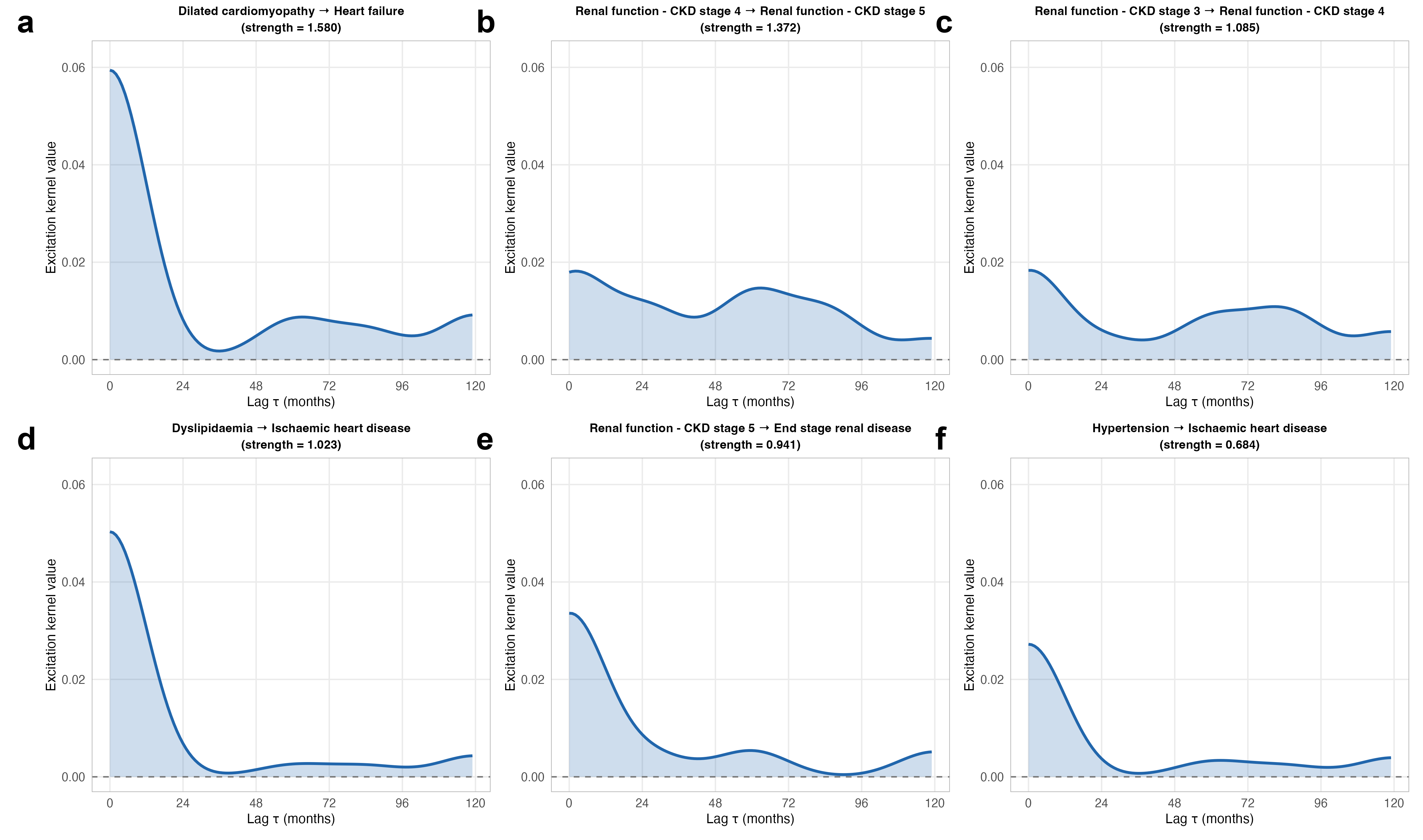}
  \caption[]{\capFigStepIf}
  \label{fig:step1-IF}
\end{figure}

Excitation kernels showed two main temporal profiles across the lag window of 1-120 months. Acute or rapidly progressive conditions showed an early peak followed by monotonic decay, whereas CKD stage-to-stage transitions showed a bimodal pattern with an initial peak and a broader secondary wave at 48-72 months (Figure~\ref{fig:step1-IF}).
\FloatBarrier

\subsection{Influence of shared risk factors}
\begin{figure}[!htbp]
  \centering
  \includegraphics[width=\linewidth]{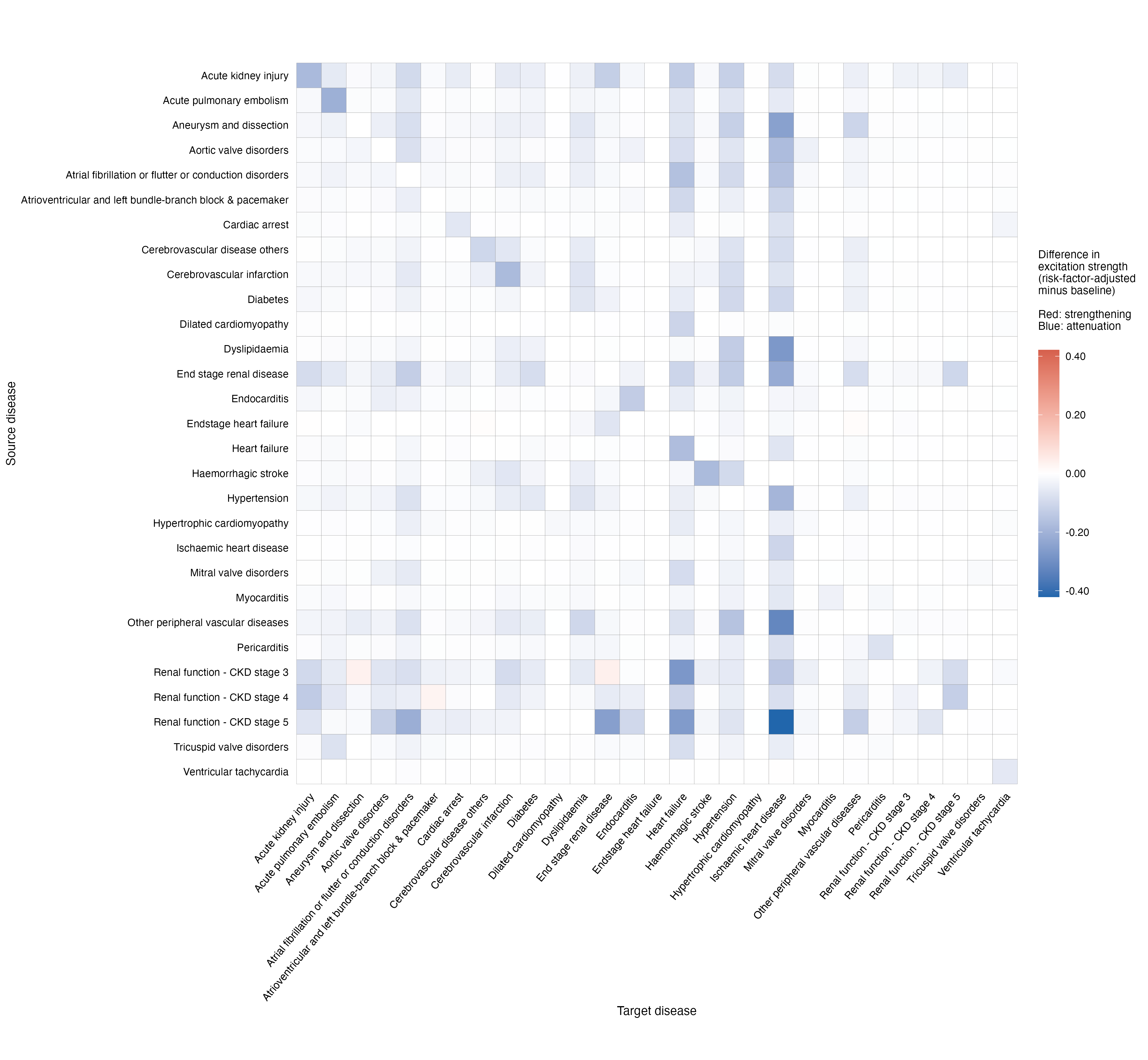}
  \caption[]{\capFigDiffStepStep}
  \label{fig:diff-step2-step1}
\end{figure}

To assess how the estimated disease-to-disease relationships changed after incorporating observed upstream risk-factor histories, we re-estimated the model after adding 38 risk-factor (RISK) event types to the input sequences, and compared the CMD-to-CMD submatrix of the resulting risk-factor-adjusted network with the baseline network. This adjustment is limited to the recorded risk factor events and therefore cannot account for unmeasured or unrecorded common causes. Expanding the model to include the risk-factor event types in the primary Danish cohort yielded a full 67$\times$67 adjacency matrix with 3,232 directed edges (density 72.0\%  across all 67$\times$67 pairs). Within this model, the CMD-to-CMD connectivity was reduced from 695 to 612 directed edges, corresponding to a density decrease from 82.6\% to 72.8\% of the 841 CMD-to-CMD pairs after risk-factor adjustment (Fig~B in S1 Appendix). The risk-factor-to-disease submatrix quantified directed Granger-causal excitation from risk factors to cardiometabolic disease incidence (Table~\ref{tab:risk_to_main_strength}, Fig~C in S1 Appendix). The strongest relationships linked CKD stage 2 to subsequent CKD stages 3 and 4, and to heart failure, spanning both renal and cardiovascular conditions. Alcoholic cardiomyopathy showed strong directed excitation of heart failure, and atherosclerosis showed excitation of both ischaemic heart disease and peripheral vascular disease, consistent with its established role as a shared upstream vascular driver. Amyloidosis to end-stage renal disease and solid tumour to ischaemic heart disease suggest additional non-classical pathways warranting further investigation. \begin{table}[ht]
\singlespacing
  \centering
  \caption[]{\capTabRiskToMainStrength}
  \label{tab:risk_to_main_strength}
  \footnotesize\setlength{\tabcolsep}{3pt}\begin{tabular}{r>{\raggedright\arraybackslash}p{0.34\linewidth}>{\raggedright\arraybackslash}p{0.34\linewidth}r}
    \toprule
    Rank & From (RISK) & To (CMD) & Strength \\
    \midrule
1  & Renal Function - CKD Stage 2 & Renal Function - CKD Stage 3 & 0.4489 \\
2  & Alcoholic Cardiomyopathy & Heart Failure & 0.3960 \\
3  & Renal Function - CKD Stage 2 & Renal Function - CKD Stage 4 & 0.3694 \\
4  & Atherosclerosis & Ischaemic Heart Disease & 0.3311 \\
5  & Atherosclerosis & Other peripheral vascular diseases & 0.3248 \\
6  & Other heart disorders & Ischaemic Heart Disease & 0.3087 \\7  & Cardiomyopathy (others) & Heart Failure & 0.3054 \\ 8  & Amyloidosis & End Stage Renal Disease & 0.2891 \\
9  & Any solid tumour without metastasis & Ischaemic Heart Disease & 0.2602 \\
10 & Renal Function - CKD Stage 2 & Heart Failure & 0.2582 \\
    \bottomrule
  \end{tabular}
\end{table}
\FloatBarrier
Risk-factor adjustment attenuated disease-to-disease connectivity, consistent with shared upstream risk factors inflating apparent disease associations in the unadjusted network (Figure~\ref{fig:diff-step2-step1}). Although the baseline and adjusted CMD-to-CMD matrices remained highly correlated (Pearson $r=0.975$), the mean element-wise difference was negative ($-$0.022), with only 30 of 841 pairs showing small positive changes. A Wilcoxon signed-rank test indicated a systematic directional shift toward attenuation in edge strengths (p~$=7.2 \times 10^{-126}$), consistent with an overall reduction in the estimated edge strengths and demonstrating that the attenuation pattern was not random noise but a coherent, directional shift. Forty pairs exceeded the 95th-percentile threshold for absolute change ($|\Delta| > 0.103$), all of which showed negative differences (Tables~H and I in S1 Appendix). The largest reductions involved cardiovascular and renal interactions, particularly links connecting advanced CKD and peripheral vascular disease with ischaemic heart disease, as well as relationships involving heart failure, dyslipidaemia, and several self-excitation terms. Substantially altered pairs were more exposed to dominant shared upstream risk factors than unaltered pairs (Wilcoxon rank-sum test, p~$<0.001$), supporting attenuation attributable to shared risk factors rather than estimation instability.

\FloatBarrier

\subsection{Robustness to cohort definition}
To assess whether the network depended on restricting the analysis to individuals with at least three CMD events, we defined an extended Danish cohort with a less restrictive inclusion criterion: at least three events of any type (CMD or RISK). This criterion additionally includes individuals with fewer CMD diagnoses but recorded risk-factor events, increasing the cohort from 503,392 to 1,141,292 individuals. The risk-factor-adjusted model (29 CMD and 38 RISK event types) was re-estimated in this cohort with the same settings, and its CMD-to-CMD submatrix was compared with that of the primary cohort. The resulting 67${\times}$67 network contained 3,227 edges, with a full-network density (71.9\%) closely matching that of the primary cohort (72.0\%). The CMD-to-CMD subnetwork was marginally denser than in the primary cohort (75.5\% vs 72.8\%; 635 edges), suggesting a modest increase in disease-to-disease excitation under the broader inclusion criterion (Fig~D in S1 Appendix). The primary and extended cohort CMD-to-CMD submatrices showed very high concordance (Pearson $r=0.996$; mean absolute difference 0.004; Fig~E in S1 Appendix). Although edge strengths differed statistically between cohorts (Wilcoxon signed-rank test, p~$=2.44 \times 10^{-8}$), the magnitude of change was small, indicating that the broader cohort definition did not structurally alter the inferred disease-to-disease network.

\subsection{External replication in UK Biobank}
To assess external replication, the same baseline model specification (CMD events only) was applied to the independent UK Biobank cohort, and the resulting network was compared with the Danish baseline network using correlation and overlap-based concordance measures. The UK Biobank replication network contained 682 of 841 directed edges (density 81.1\%, Figs~F and G in S1 Appendix), closely comparable to the Danish baseline network (82.6\%). Edge-strength Pearson correlation across all 841 pairs was $r = 0.74$, and 27/42 of the top 5\% Danish edges (64.3\%) ranked in the top 5\% of the UK~Biobank network (Jaccard 0.47;
Table~\ref{tab:cross-country}), indicating moderate-to-strong cross-population reproducibility of dominant Granger-causal pathways despite differences in cohort composition and clinical coding systems. 
\begin{table}[ht]
\singlespacing
  \centering
  \caption[]{\capTabCrossCountry}
  \label{tab:cross-country}
  \footnotesize\setlength{\tabcolsep}{3pt}\begin{tabular}{>{\raggedright\arraybackslash}p{0.76\linewidth}rr}
    \toprule
    Directed relationship & DNPR & UK Biobank \\
    \midrule
    Dilated cardiomyopathy $\to$ Heart failure & 1.58 & 0.82 \\
    Renal Function - CKD Stage~4 $\to$ Renal Function - CKD Stage~5 & 1.37 & 1.10 \\
    Renal Function - CKD Stage~3 $\to$ Renal Function - CKD Stage~4 & 1.09 & 0.49 \\
    Acute pulmonary embolism $\to$ Acute pulmonary embolism & 1.03 & 0.92 \\
    Dyslipidaemia $\to$ Ischaemic heart disease & 1.02 & 0.95 \\
    Renal Function - CKD Stage~5 $\to$ End stage renal disease & 0.94 & 0.87 \\
    Haemorrhagic stroke $\to$ Haemorrhagic stroke & 0.81 & 0.45 \\
    Ventricular tachycardia $\to$ Ventricular tachycardia & 0.80 & 0.90 \\
    Endocarditis $\to$ Endocarditis & 0.79 & 0.37 \\
    Hypertension $\to$ Ischaemic heart disease & 0.68 & 0.52 \\
    Atrial fibrillation/flutter/conduction disorders $\to$ Heart failure & 0.65 & 0.45 \\
    Cerebrovascular infarction $\to$ Cerebrovascular infarction & 0.65 & 0.29 \\
    Dyslipidaemia $\to$ Hypertension & 0.64 & 0.84 \\
    Renal Function - CKD Stage~5 $\to$ Ischaemic heart disease & 0.59 & 0.37 \\
    Renal Function - CKD Stage~3 $\to$ Ischaemic heart disease & 0.59 & 0.52 \\
    Cerebrovascular disease (other) $\to$ Cerebrovascular disease (other) & 0.57 & 0.36 \\
    Acute kidney injury $\to$ Acute kidney injury & 0.51 & 1.28 \\
    Pericarditis $\to$ Pericarditis & 0.50 & 0.42 \\
    Aortic valve disorders $\to$ Ischaemic heart disease & 0.49 & 0.28 \\
    Renal Function - CKD Stage~3 $\to$ Heart failure & 0.42 & 0.43 \\
    Renal Function - CKD Stage~3 $\to$ Acute kidney injury & 0.40 & 1.44 \\
    Renal Function - CKD Stage~5 $\to$ Aortic valve disorders & 0.39 & 0.30 \\
    End stage renal disease $\to$ Renal Function - CKD Stage~5 & 0.39 & 0.60 \\
    Renal Function - CKD Stage~5 $\to$ Heart failure & 0.36 & 0.36 \\
    Renal Function - CKD Stage~4 $\to$ Acute kidney injury & 0.36 & 1.14 \\
    Renal Function - CKD Stage~4 $\to$ Heart failure & 0.35 & 0.30 \\
    Renal Function - CKD Stage~5 $\to$ Atrial fibrillation/flutter/conduction disorders & 0.33 & 0.29 \\
    \bottomrule
  \end{tabular}
\end{table}
\FloatBarrier

The UK Biobank showed substantially stronger excitation from advanced CKD to acute kidney injury than the Danish network. The full element-wise difference is shown in Fig~H in S1 Appendix. Among the 752 edges present in at least one cohort, 625 (83.1\%) were shared, 70 (9.3\%) were exclusive to the Danish network, and 57 (7.6\%) were exclusive to the UK~Biobank network. The strongest country-exclusive edges and the most rank-discordant shared edges are reported in Table~J in S1 Appendix. These findings support cross-population reproducibility of the inferred network despite differences in population composition, healthcare systems, and disease ascertainment.

\subsection{Sex-stratified disease progression networks}
\begin{figure}[!htbp]
  \centering
  \includegraphics[width=\linewidth]{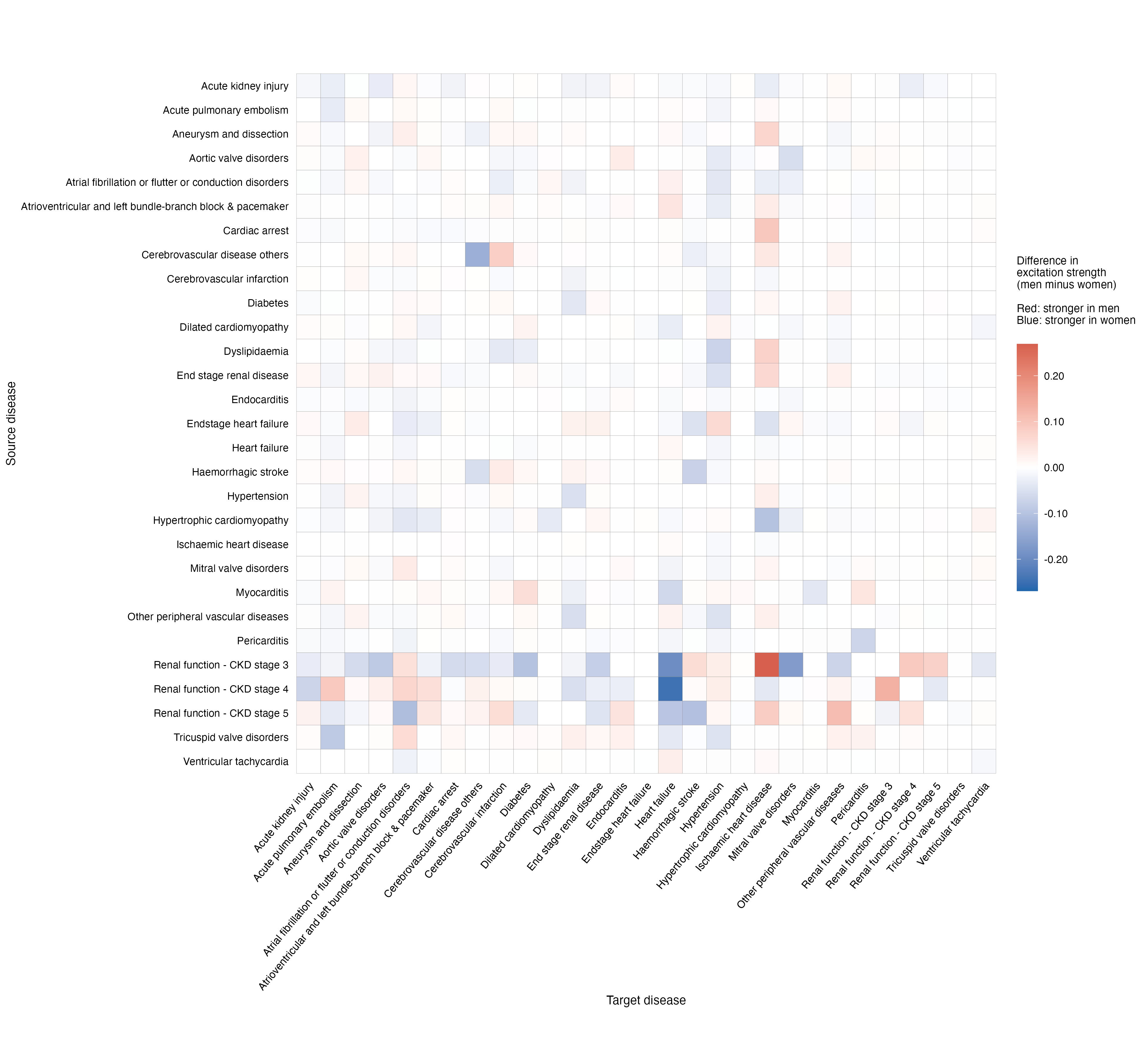}
  \caption[]{\capFigDiffStratificationSex}
  \label{fig:diff-stratification_sex}
\end{figure}

Sex-stratified analyses were conducted in the primary Danish cohort using sex information from the Danish Central Person Register, comprising 195,423 women (mean events per individual 5.03, range 3-79) and 307,969 men (6.32, range 3–120). The baseline model (CMD events only) was re-estimated separately in women and men. Lifetime CMD event prevalence by sex is shown in Fig~I in S1 Appendix. The strongest directed relationships were highly concordant across strata (Table~\ref{tab:sex_stratified_danish}; Fig~J in S1 Appendix). Dilated cardiomyopathy to heart failure was the strongest interaction in both women and men, and CKD progression, together with self-excitation of heart failure and ischaemic heart disease, were consistently observed. Overall, nine of the ten strongest edges were shared between women and men.
\begin{table}[htb]
\singlespacing
\centering
\caption[]{\capTabSexStratifiedDanish}
\label{tab:sex_stratified_danish}
\scriptsize\setlength{\tabcolsep}{3pt}\begin{tabular}{cp{4.3cm}cp{4.3cm}c}\toprule
Rank & Female & Strength & Male & Strength \\
\midrule
1 & Dilated cardiomyopathy $\to$ Heart failure & 1.57 & Dilated cardiomyopathy $\to$ Heart failure & 1.54 \\
2 & CKD Stage~4 $\to$ CKD Stage~5 & 1.25 & CKD Stage~4 $\to$ CKD Stage~5 & 1.21 \\
3 & Heart failure $\to$ Heart failure & 1.09 & Heart failure $\to$ Heart failure & 1.11 \\
4 & Acute pulmonary embolism $\to$ Acute pulmonary embolism & 1.04 & Dyslipidaemia $\to$ Ischaemic heart disease & 1.07 \\
5 & Dyslipidaemia $\to$ Ischaemic heart disease & 0.99 & Acute pulmonary embolism $\to$ Acute pulmonary embolism & 1.01 \\
6 & Ischaemic heart disease $\to$ Ischaemic heart disease & 0.99 & CKD Stage~3 $\to$ CKD Stage~4 & 0.99 \\
7 & CKD Stage~5 $\to$ End stage renal disease & 0.94 & Ischaemic heart disease $\to$ Ischaemic heart disease & 0.98 \\
8 & CKD Stage~3 $\to$ CKD Stage~4 & 0.90 & CKD Stage~5 $\to$ End stage renal disease & 0.90 \\
9 & Haemorrhagic stroke $\to$ Haemorrhagic stroke & 0.83 & Ventricular tachycardia $\to$ Ventricular tachycardia & 0.80 \\
10 & Ventricular tachycardia $\to$ Ventricular tachycardia & 0.81 & Endocarditis $\to$ Endocarditis & 0.78 \\
\bottomrule
\end{tabular}
\end{table}
\FloatBarrier
Element-wise comparison of the sex-stratified networks showed modest sex-specific differences (Wilcoxon signed-rank test, p~$=0.0058$) (Figure~\ref{fig:diff-stratification_sex}; Tables~K--L in S1 Appendix). Kidney-cardiovascular interactions were generally stronger in men, particularly relationships linking CKD Stage 3 and 5 with ischaemic heart disease. In women, stronger effects were observed for CKD progression and heart failure, and for CKD Stage 3 to mitral valve disorders.
\FloatBarrier

\section{Discussion}
We estimated directed networks of cardiometabolic disease relationships from nationwide longitudinal hospital records using multivariate Hawkes processes. The framework models clinical events jointly in continuous time, capturing both their ordering and the intervals between them without requiring time discretisation. It therefore extends co-occurrence networks and diagnosis-ordering approaches by estimating how the history of one disease contributes to the subsequent event rate of another, conditional on the histories of the other modelled conditions. Including recorded risk-factor events further allowed us to examine how these disease-to-disease relationships changed when additional clinical histories were considered. Applied to 25 years of Danish registry data, the framework identified a densely connected network dominated by strong cardiorenal relationships. The principal pathways were largely preserved after incorporating recorded risk factors and broadening the cohort definition. Replication in the UK Biobank supported cross-population concordance, particularly among the strongest relationships, while sex-stratified analyses identified a shared core alongside differences in edge strengths. Together, these findings support the use of routinely collected hospital records to estimate time-resolved disease networks and prioritise candidate progression pathways for further investigation. Their Granger-causal interpretation concerns temporally ordered predictive relationships rather than counterfactual causal effects.

The framework provides a reusable way to convert longitudinal clinical event data into a population-level representation of disease progression, describing both the strength and temporal profiles of directed predictive relationships. Its outputs can support population health research by prioritising candidate pathways for external replication, mechanistic investigation, and subsequent studies of prevention. Applying the framework to other health-record systems requires clinically comparable event definitions and careful consideration of differences in coding and disease ascertainment.

The inferred baseline network was dense, consistent with the interconnected nature of cardiometabolic multimorbidity, but the strongest effects were concentrated in clinically consequential progression pathways. Ischaemic heart disease emerged as the major convergence point, whereas CKD stages showed high out-degree, acting as upstream nodes in the estimated network, with directed excitation towards renal and cardiovascular endpoints. Two categories of edges in our results warrant a shared ascertainment caveat. The high weighted in-degree of hypertension probably reflects recording patterns in the DNPR, where hypertension is often registered during hospital contacts for other conditions rather than at clinical onset. A related effect may partly explain the prominence of the CKD staging cascade among our strongest edges: because CKD stage is assigned from clinician-ordered estimated glomerular filtration rate (eGFR) testing, a stage 3 diagnosis increases the likelihood of subsequent testing, which in turn increases the likelihood of detecting stage 4 shortly afterwards, a testing-frequency effect that is difficult to fully separate from genuine biological progression using diagnosis-based event data alone. Although hypertension onset could, in principle, be approximated from the general practitioner records or prescription data, correcting hypertension but not other conditions would introduce an event-specific adjustment and could bias the inferred network. We therefore retained hospital-recorded event times throughout, and interpret both patterns as limitations of hospital-based ascertainment rather than of the modelling framework, underscoring the general importance of distinguishing recording and surveillance artefacts from biological disease progression when interpreting any single edge in this network. The two temporal profiles identified from the excitation kernels further suggest that the framework can distinguish short-term risk elevation after acute or rapidly progressive conditions from slower, bimodal progression dynamics in chronic disease, although the absence of similar bimodal patterns in some chronic disease pairs may partly reflect imprecision in hospital registration dates rather than a true absence of delayed biological effects.

Incorporating the histories of 38 recorded risk-factor event types attenuated disease-to-disease connectivity, with all substantially altered pairs showing negative differences. This direction is expected if shared upstream risk factors inflate apparent disease-to-disease associations, as seen in observational multimorbidity studies after adjustment for traditional cardiovascular risk factors~\citep{kivimaki2022body}. We note, however, that our 38 risk-factor categories are themselves diagnosis- and procedure-based; we lacked continuous measures such as blood pressure, lipid panels, glycated haemoglobin, body-mass index, or medication exposure, so residual confounding from subclinical or undiagnosed risk factors remains possible even among the most attenuated pairs. Within this constraint, the strongest attenuations occurred for pairs most exposed to dominant risk factors, supporting attenuation attributable to shared risk factors rather than estimation instability. Nevertheless, the global network structure was preserved after adjustment, indicating that the dominant progression pathways were not fully explained by the recorded shared risk-factor histories. Risk-factor-to-disease effects provided an internal validation check for the framework: atherosclerosis showed strong directed excitation of both ischaemic heart disease and peripheral vascular disease, consistent with its established role as a shared upstream vascular driver and serving as a positive internal control for the framework’s ability to recover well-established cardiometabolic relationships~\citep{marassi2023}. Attenuation of self-excitation for acute pulmonary embolism, acute kidney injury, and heart failure suggests that part of the apparent recurrence risk in the unadjusted model reflected shared upstream risk-factor dynamics rather than direct event recurrence. The extended Danish cohort showed a near-identical network structure to the primary cohort, suggesting that the inferred Granger-causal network was stable under the less restrictive extended cohort definition and not driven solely by the selection of heavily multimorbid individuals. The extended cohort comprised a higher proportion of female individuals than the primary cohort, which may reflect both the lower overall incidence of cardiometabolic diseases in women and the possibility that clinical coding practice and diagnostic thresholds for conditions such as ischaemic heart disease and chronic kidney disease may differ by sex, with historically lower rates of investigation and documentation in women~\citep{zhu2025half}.

Cross-national replication in the UK Biobank further supported reproducibility across healthcare systems, coding frameworks, and recruitment strategies, though this reproducibility was strongest for the highest-strength pathways rather than uniform across the full network. Some differences were clinically plausible, including the stronger excitation from advanced CKD to acute kidney injury observed in the UK Biobank, which may reflect differences in acute kidney injury ascertainment, inpatient coding, procedure-related kidney injury, or the absence of outpatient records. Consistent with this, self-excitation terms were generally stronger in the Danish network, where outpatient data contribute to event sequences, which may increase the observed recurrence of chronic conditions. Because UK Biobank participants are healthier and more socioeconomically advantaged than the general population, these comparisons should be interpreted as evidence of methodological reproducibility rather than direct epidemiological equivalence. Sex-stratified analyses showed a highly conserved core network, with nine of the ten strongest directed relationships shared across women and men. Stronger kidney-to-ischaemic heart disease and kidney-to-peripheral vascular disease effects in men are consistent with evidence that cardiorenal risk associated with CKD may be more strongly expressed in men, which could arise from sex differences in hormonal regulation and haemodynamic responses to renal dysfunction. Conversely, stronger CKD effects on heart failure and mitral valve disorders in women may reflect sex-specific patterns of cardiac remodelling in response to renal impairment and warrant further investigation~\citep{shah2024sex, yang2025sex}.

Beyond population-level network discovery, the estimated disease-to-disease connectivity could support future patient-level applications. By combining the population-derived network with an individual’s clinical event history, the framework could be used to estimate the most likely subsequent disease events and identify progression pathways that might benefit from targeted preventive intervention. This could provide a basis for precision prevention strategies tailored to individual disease histories.

Several limitations should be acknowledged. First, our analyses were based on hospital contact records, which preferentially capture severe or diagnosed disease and miss conditions managed exclusively in primary care or those that remain undiagnosed, potentially biasing the network towards advanced disease states. Second, the non-negativity constraint on excitation kernels restricts the model to excitatory effects and cannot represent inhibitory relationships, such as reductions in recurrence after successful treatment; as a consequence, this framework can identify upstream events associated with increased subsequent risk, but cannot on its own identify exposures or treatments that are already protective within the data. Third, residual confounding remains possible despite adjustment for 38 risk-factor event types, particularly from unmeasured genetic, lifestyle, and socioeconomic factors, and from the diagnosis-based nature of our risk-factor definitions. Fourth, right-censoring at death does not account for the competing-risks structure of this setting, given that mortality is plausibly correlated with several of the modelled disease states; this could bias excitation estimates for the highest-mortality pathways. Finally, Granger causality identifies predictive, temporally ordered relationships but does not establish counterfactual causation, and the strength of the Granger-causal interpretation depends on the extent to which relevant common causes are captured in the event sequences; we treat the resulting networks as hypothesis-generating rather than confirmatory. The analysis was limited to the cardiometabolic domain, and estimated edge strengths may reflect biological mechanisms, coding practices, or healthcare system behaviour to varying degrees across conditions. Future work incorporating primary care records, laboratory and prescription data, and broader clinical domains would improve interpretability and expand the scope of the framework.

In conclusion, this study shows that directed Granger-causal disease networks can be estimated from nationwide longitudinal electronic health records using a multivariate Hawkes process framework, providing a population-level, time-resolved representation of cardiometabolic multimorbidity. By showing which relationships persisted and which attenuated after incorporating recorded upstream risk-factor histories, this framework offers a principled approach for prioritising candidate progression pathways and generating hypotheses for subsequent causal or interventional investigation.

\section*{Data Availability}
Individual-level Danish National Patient Register data cannot be made publicly available because they are subject to Danish data-protection regulations. Access may be requested from the Danish Health Data Authority subject to the applicable approval procedures. UK Biobank data are available to eligible researchers through the UK Biobank access procedure.

\section*{Code Availability}

Custom code for data preprocessing, Hawkes-process model fitting, network construction and comparison, simulation analyses, and figure generation is publicly available at the project repository: \url{https://github.com/NicoleFontana/granger-causal-multimorbidity-networks}. Because individual-level data from the Danish National Patient Register and UK Biobank cannot be redistributed, the repository includes synthetic data matching the required input structure to enable reproduction of the analysis workflow. Hawkes-process estimation builds on the publicly available Hawkes Process Toolkit~\citep{xu2016}.

\section*{Acknowledgments}
This study was approved by the Danish Health Data Authority (FSEID-00003092 and FSEID00004491) and the Danish Data Protection Agency (SUND-2017-57), and is registered under the General Data Protection Regulation record of processing activities (ref: 514-0255/18-3000). Ethical approval and informed consent are not required for registry-based studies in Denmark. This study used data from the UK Biobank Resource under Application Number 102297.\\
The research activities of NF, FI, and PS were supported by MUR under the “Dipartimento di Eccellenza 2023–2027” grant.\\
FI acknowledges the National Plan for NRRP Complementary Investments "Advanced Technologies for Human-centred Medicine" (PNC0000003).\\
Generative AI tools (ChatGPT and Claude) were used during manuscript preparation to assist with language editing, manuscript organisation, and organisation and documentation of the reproducibility code repository. They were not used to generate or analyse study data. All AI-assisted outputs were critically reviewed and verified by the authors, who take full responsibility for the final manuscript and code.\\

\section*{Competing Interests}
NF, ADH, FI, PS and EDA declare no competing interests.
SB reports ownerships in Novo Nordisk A/S, Lundbeck A/S, Hoba Therapeutics Aps, Eli Lilly \& Co Inc outside the submitted work.

\clearpage
\newgeometry{margin=2cm}
\fontsize{10}{12}\selectfont
\setlength{\parindent}{0pt}
\setlength{\parskip}{5pt}
\renewcommand{\theHsection}{supp.\arabic{section}}
\renewcommand{\theHfigure}{supp.\arabic{figure}}
\renewcommand{\theHtable}{supp.\arabic{table}}
\renewcommand{\theHequation}{supp.\arabic{equation}}

\clearpage
\newcommand{\supptablesize}{\fontsize{8}{9.6}\selectfont}
\setcounter{section}{0}
\setcounter{figure}{0}
\setcounter{table}{0}
\setcounter{equation}{0}

\renewcommand{\thesection}{\arabic{section}}
\renewcommand{\thefigure}{\Alph{figure}}
\renewcommand{\thetable}{\Alph{table}}
\renewcommand{\theequation}{\arabic{equation}}

\section*{\centering \Large S1 Appendix. Supplementary information}
\vspace{4mm}

\begin{center}
    {\Large\bfseries
    Mapping relationships in cardiometabolic disease progression through directed networks: Insights from nationwide longitudinal health records
    \par}

    \vspace{5mm}

    {\large
    Nicole Fontana,
    Amalie Dahl Haue,
    Emanuele Di Angelantonio,\\[2mm]
    Piercesare Secchi,
    S{\o}ren Brunak,
    Francesca Ieva
    \par}
\end{center}

\vspace{6mm}

\section*{Contents}
\subsection*{Figures}
\begin{tabularx}{\linewidth}{@{}Xr@{}}
Fig~\ref{sfig:infectivity-matrix} \quad Baseline excitation matrix (primary Danish cohort) \dotfill & \pageref{sfig:infectivity-matrix} \\
Fig~\ref{sfig:ad-matrix-step2} \quad Risk-factor-adjusted excitation matrix (primary Danish cohort) \dotfill & \pageref{sfig:ad-matrix-step2} \\
Fig~\ref{sfig:risk-heatmaps} \quad Risk factor excitation matrix \dotfill & \pageref{sfig:risk-heatmaps} \\
Fig~\ref{sfig:ad-matrix-step3} \quad Risk-factor-adjusted excitation matrix (extended Danish cohort) \dotfill & \pageref{sfig:ad-matrix-step3} \\
Fig~\ref{sfig:diff-step3-step2} \quad Impact of extending the cohort definition on disease-to-disease excitation strength \dotfill & \pageref{sfig:diff-step3-step2} \\
Fig~\ref{sfig:ukb-adj-matrix} \quad UK Biobank excitation matrix \dotfill & \pageref{sfig:ukb-adj-matrix} \\
Fig~\ref{sfig:ukb-network} \quad UK Biobank directed Granger-causal disease network \dotfill & \pageref{sfig:ukb-network} \\
Fig~\ref{sfig:ukb-diff} \quad Cross-country difference in Granger-causal network structure \dotfill & \pageref{sfig:ukb-diff} \\
Fig~\ref{sfig:sex-prevalence} \quad Lifetime CMD event prevalence by sex \dotfill & \pageref{sfig:sex-prevalence} \\
Fig~\ref{sfig:ad-matrix-sex} \quad Baseline excitation matrix stratified by sex \dotfill & \pageref{sfig:ad-matrix-sex} \\
\end{tabularx}

\subsection*{Tables}
\begin{tabularx}{\linewidth}{@{}Xr@{}}
Table~\ref{stab:disease-defs} \quad Complete cardiometabolic disease and risk factor definitions \dotfill & \pageref{stab:disease-defs} \\
Table~\ref{stab:grid-search} \quad Hyperparameter grid search results \dotfill & \pageref{stab:grid-search} \\
Table~\ref{tab:sim-primary} \quad Primary simulation results at analytical scale \dotfill & \pageref{tab:sim-primary} \\
Table~\ref{tab:sim-sparsity} \quad Sensitivity to network sparsity \dotfill & \pageref{tab:sim-sparsity} \\
Table~\ref{tab:danish_cmd_cohort} \quad Total number of events and \% of patients with CMD diseases \dotfill & \pageref{tab:danish_cmd_cohort} \\
Table~\ref{tab:top10-literature} \quad Directed Granger-causal relationships supported by the literature \dotfill & \pageref{tab:top10-literature} \\
Table~\ref{stab:centrality} \quad Weighted in- and out-degree centrality (29 CMD events) \dotfill & \pageref{stab:centrality} \\
Table~\ref{tab:top_differences} \quad Top 40 largest differences, primary vs risk-factor-adjusted \dotfill & \pageref{tab:top_differences} \\
Table~\ref{tab:confounder-ranking} \quad Main shared risk factor for each substantially altered disease pair \dotfill & \pageref{tab:confounder-ranking} \\
Table~\ref{stab:cross-country-excl} \quad Cross-country edge comparison (DNPR vs UK Biobank) \dotfill & \pageref{stab:cross-country-excl} \\
Table~\ref{tab:sex_increase_male} \quad Sex-stratified relationships increasing from females to males \dotfill & \pageref{tab:sex_increase_male} \\
Table~\ref{tab:sex_decrease_male} \quad Sex-stratified relationships decreasing from females to males \dotfill & \pageref{tab:sex_decrease_male} \\
\end{tabularx}

\subsection*{Notes}
\begin{tabularx}{\linewidth}{@{}Xr@{}}
Note~\ref{supp:method1} \quad Model specification: multivariate Hawkes point process with MLE-SGL \dotfill & \pageref{supp:method1} \\
Note~\ref{supp:sim} \quad Simulation study design and results \dotfill & \pageref{supp:sim} \\
\end{tabularx}

References \dotfill \pageref{supp:references}
\clearpage

\section*{Supplementary Figures}

\begin{figure}[htb]
  \centering
  \includegraphics[width=0.88\textwidth]{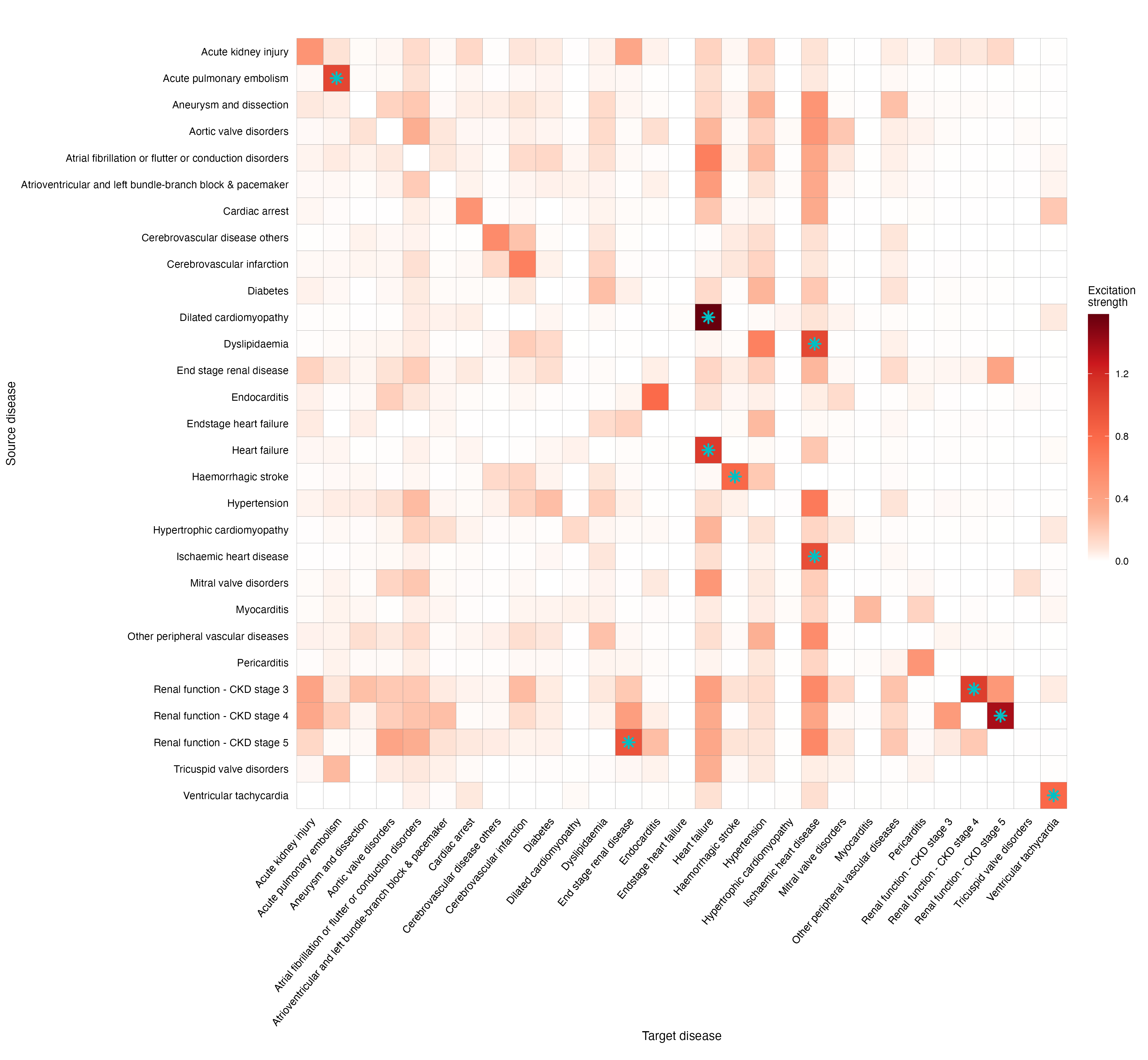}
  \caption{\textbf{Baseline excitation matrix (primary Danish cohort, CMD events).} Heatmap of the full $29 \times 29$ CMD $\to$ CMD matrix of integrated excitation strengths estimated from the primary Danish cohort (CMD events). Rows, source diseases; columns, target diseases. Asterisks mark the ten strongest baseline connections (Table 1 in the main manuscript).}
  \label{sfig:infectivity-matrix}
\end{figure}
\newpage
\begin{figure}[htb]
  \centering
  \includegraphics[width=0.88\textwidth]{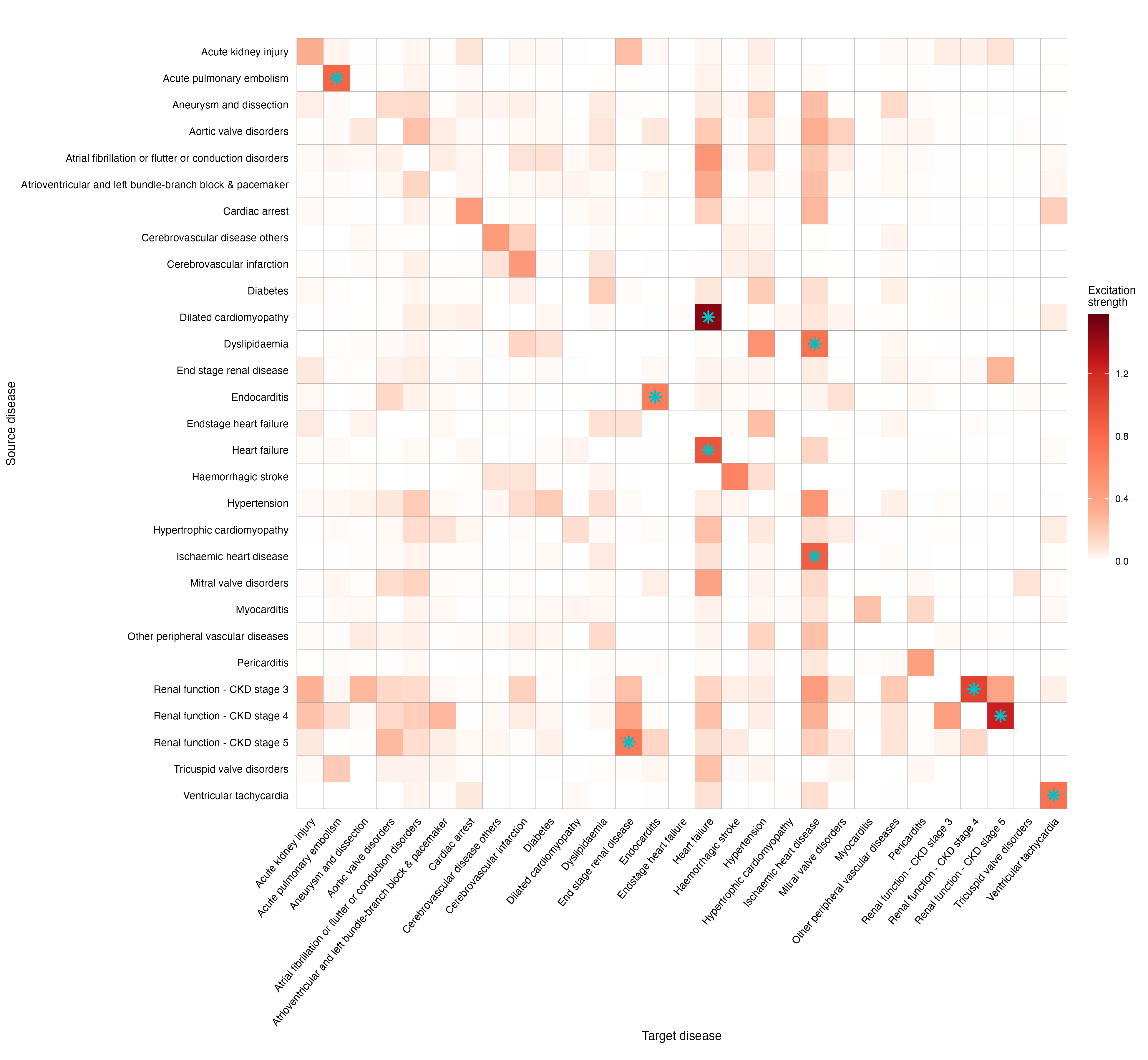}
  \caption{\textbf{Risk-factor-adjusted excitation matrix (primary Danish cohort, CMD and RISK events).} Heatmap of the full $29 \times 29$ CMD $\to$ CMD submatrix of integrated excitation strengths, estimated after including 38 risk factor event types ($D = 67$). Rows, source diseases; columns, target diseases. Asterisks mark the ten strongest connections in this matrix.}
  \label{sfig:ad-matrix-step2}
\end{figure}
\newpage

\begin{figure}[htb]
  \centering
  \includegraphics[width=0.88\textwidth]{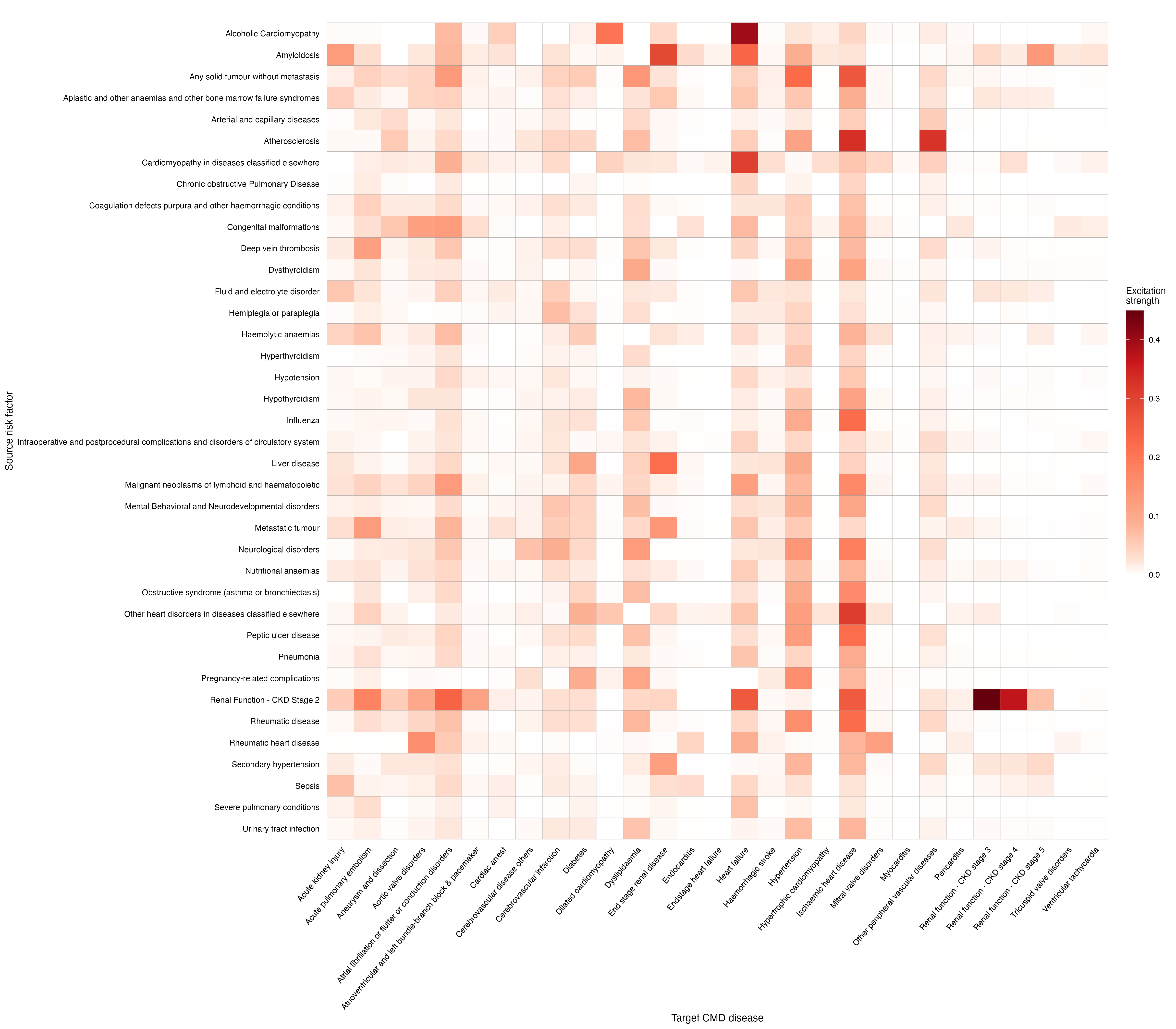}
  \caption{\textbf{Risk factor excitation matrix.} Full $38 \times 29$ RISK $\to$ CMD heatmap of integrated excitation strengths for the primary Danish cohort with CMD and RISK events (risk-factor-adjusted model). Rows, source risk factors; columns, target CMD diseases.}
  \label{sfig:risk-heatmaps}
\end{figure}
\newpage

\begin{figure}[htb]
  \centering
  \includegraphics[width=0.88\textwidth]{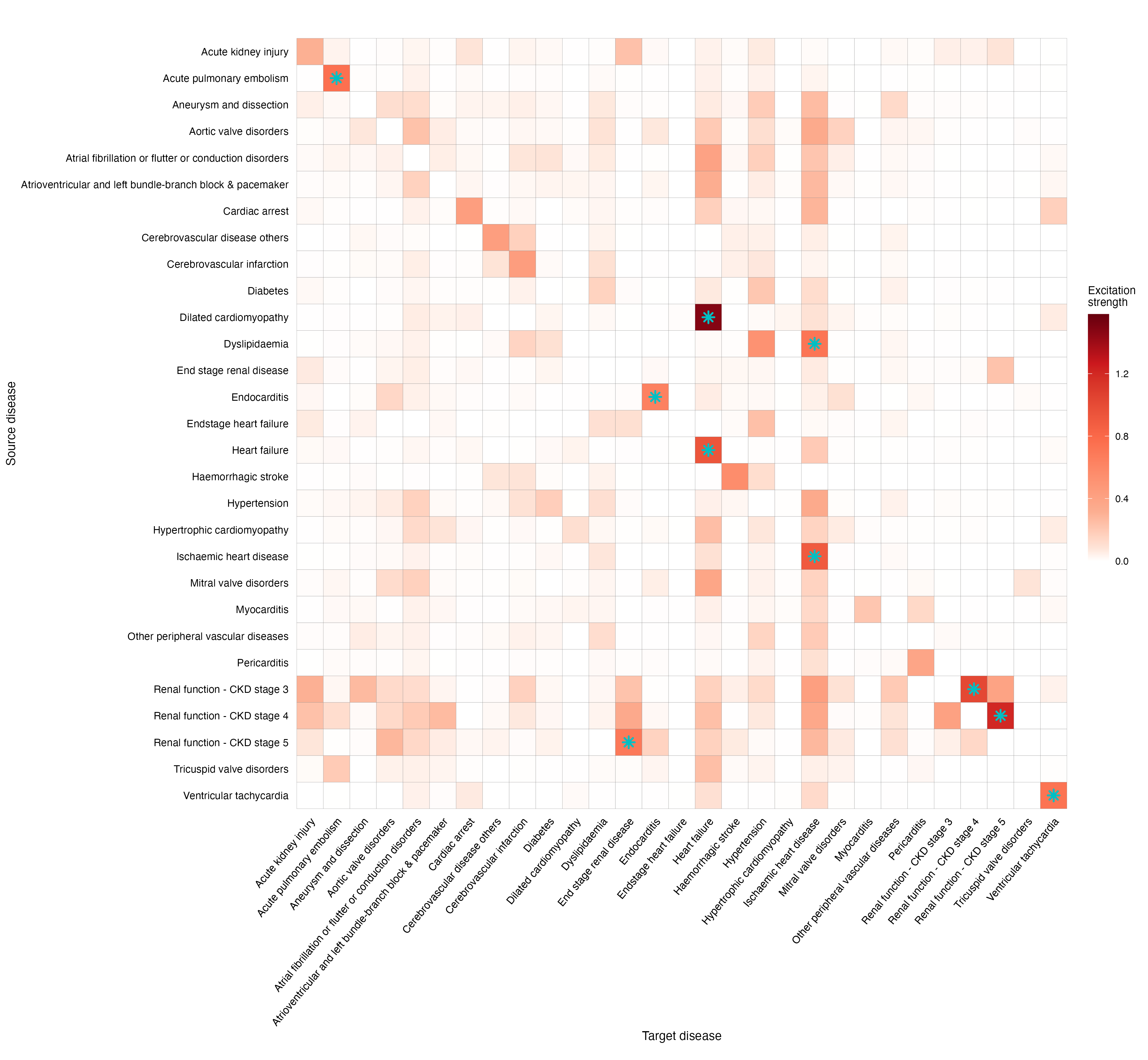}
  \caption{\textbf{Risk-factor-adjusted excitation matrix (extended Danish cohort, CMD and RISK events).} Heatmap of the full $29 \times 29$ CMD $\to$ CMD submatrix of integrated excitation strengths, estimated after including 38 risk factor event types ($D = 67$). Rows, source diseases; columns, target diseases. Asterisks mark the ten strongest connections in this matrix.}
  \label{sfig:ad-matrix-step3}
\end{figure}
\newpage

\begin{figure}[htb]
  \centering
  \includegraphics[width=0.88\textwidth]{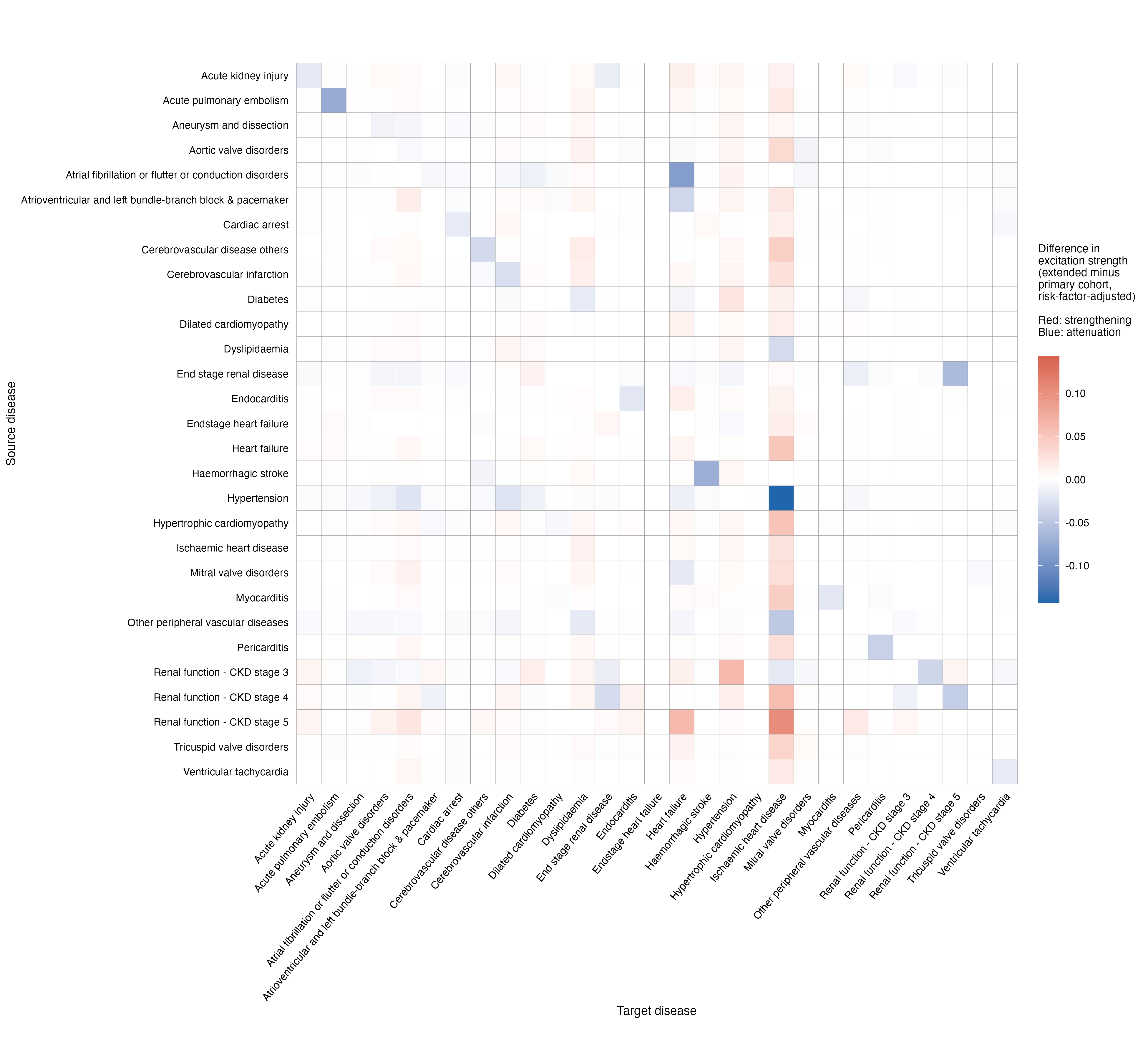}
  \caption{\textbf{Impact of extending the cohort definition on disease-to-disease excitation strength (extended minus primary).} Heatmap of the difference, where each cell shows the change in excitation strength for the corresponding directed pair after considering a broader population. Negative values (blue) indicate attenuation in the broader population; positive values (red) indicate strengthening in the broader population. Both matrices are CMD-to-CMD submatrices of risk-factor-adjusted models. The colour bar gives the difference in excitation strength.}
  \label{sfig:diff-step3-step2}
\end{figure}
\newpage

\begin{figure}[htb]
  \centering
  \includegraphics[width=0.88\textwidth]{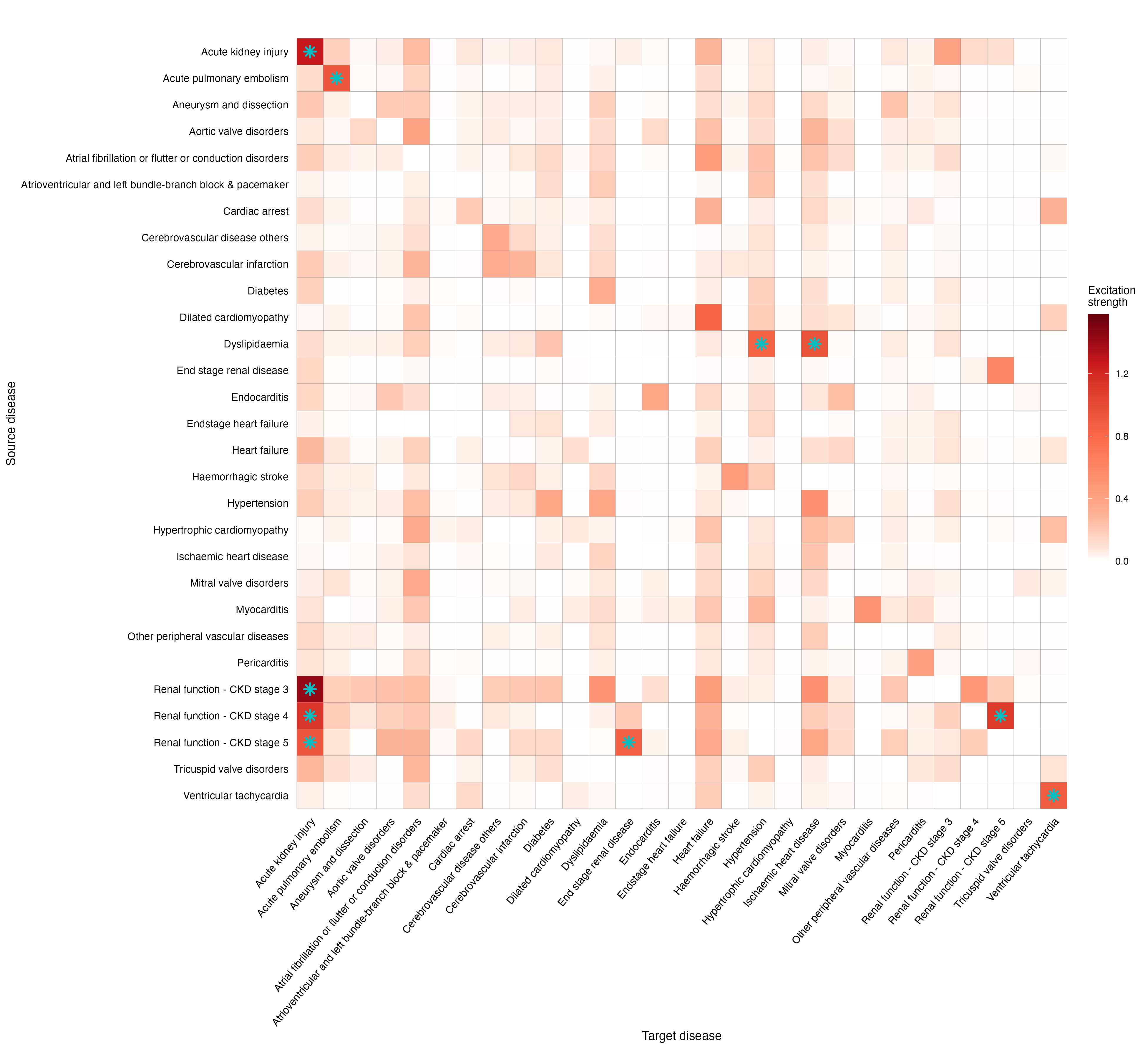}
  \caption{
  \textbf{UK Biobank excitation matrix (UK Biobank replication cohort, CMD events).} Heatmap of the full $29 \times 29$ CMD $\to$ CMD matrix of integrated excitation strengths estimated from the UK Biobank replication cohort (CMD events). Rows, source diseases; columns, target diseases. Asterisks mark the ten strongest connections in the UK Biobank network.}
  \label{sfig:ukb-adj-matrix}
\end{figure}
\newpage
\begin{figure}[htb]
  \centering
  \includegraphics[width=0.88\textwidth]{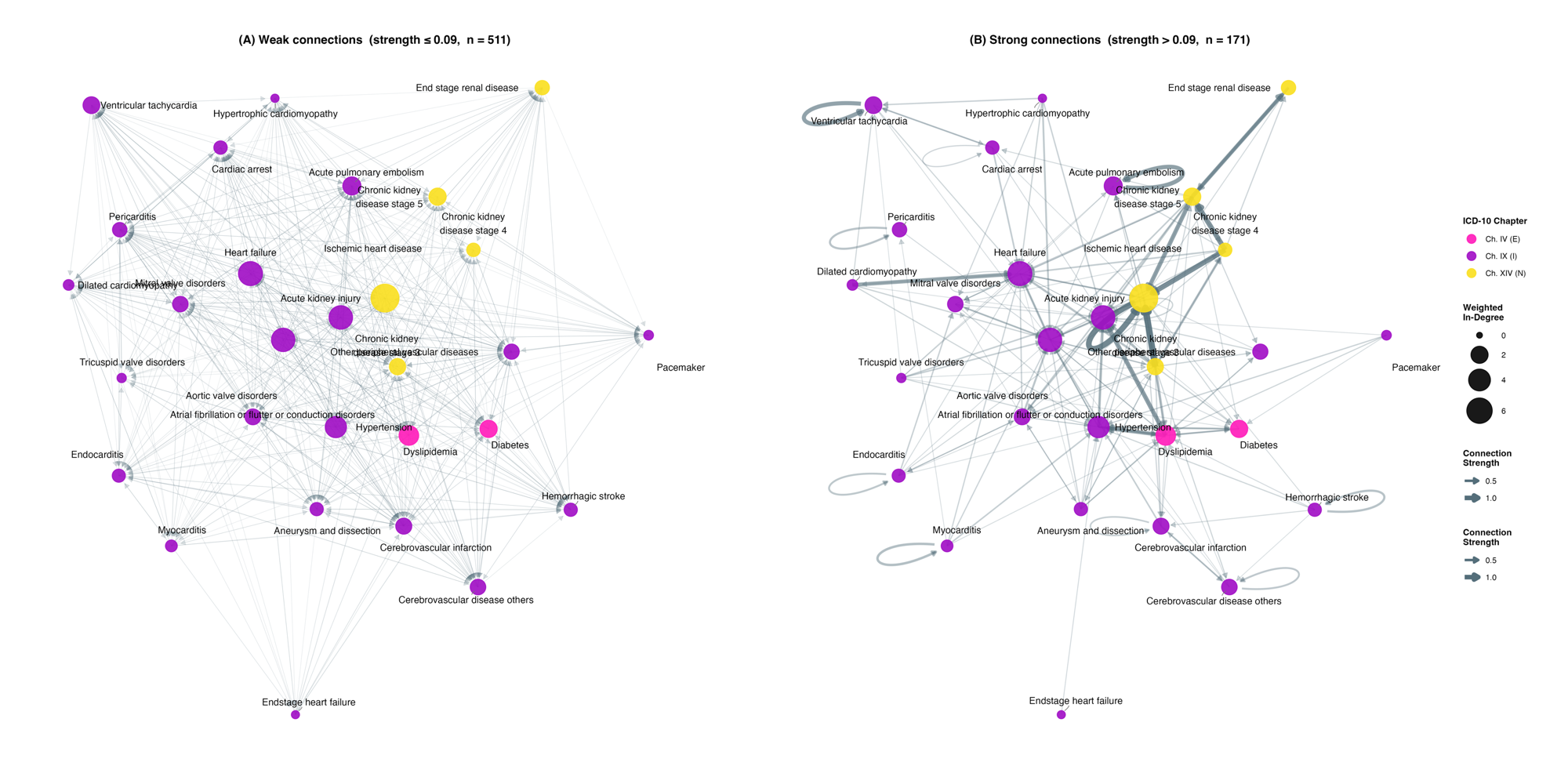}
  \caption{\textbf{UK Biobank directed Granger-causal disease network (UK Biobank replication cohort, CMD events)}. Directed graph is split by edge strength at the 75\textsuperscript{th} percentile (strength 0.09) only for graphical reasons.  \textbf{a} Weak connections (below threshold; 511 edges);  \textbf{b} strong connections (above threshold; 171 edges; 682 edges in total). Node size is proportional to weighted in-degree centrality; edge width reflects excitation strength. Node colour denotes the ICD-10 chapter of the primary disease definition: purple, Chapter~IX (diseases of the circulatory system, codes I); pink, Chapter~IV (endocrine, nutritional
  and metabolic diseases, codes E); yellow, Chapter~XIV (diseases of the
  genitourinary system, codes N). For readability, two labels are abbreviated: Pacemaker
  refers to atrioventricular and left bundle-branch block \& pacemaker; Chronic kidney disease stage 3/4/5 refers to renal function - CKD stage 3, 4, and 5, respectively. Self-loops denote self-excitation. The full $29 \times 29$ matrix is shown in Fig~\ref{sfig:ukb-adj-matrix}.}
  \label{sfig:ukb-network}
\end{figure}
\newpage

\begin{figure}[htb]
  \centering
 \includegraphics[width=0.88\textwidth]{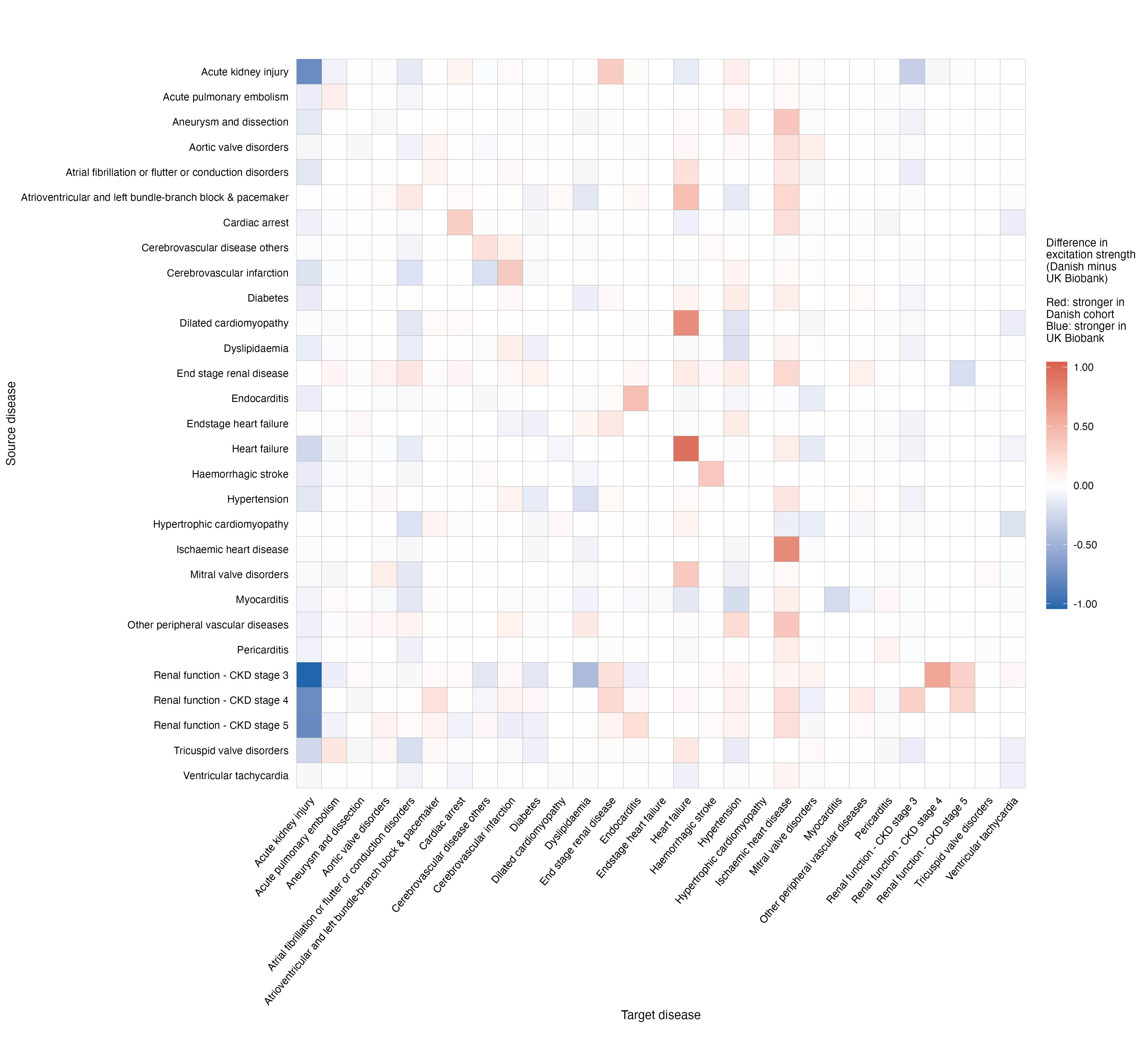}
  \caption{\textbf{Cross-country difference in Granger-causal network structure (Danish cohort minus UK Biobank, CMD events).} Element-wise difference of the $29 \times29$ excitation matrices between the primary Danish cohort and UK Biobank (both CMD-only, $D = 29$). Positive values (red) indicate excitation stronger in the Danish cohort; negative values (blue) indicate excitation stronger in the UK Biobank. Rows, source diseases; columns, target diseases. The colour bar gives the difference in excitation strength.}
  \label{sfig:ukb-diff}
\end{figure}
\newpage

\begin{figure}[htb]
  \centering
  \includegraphics[width=0.88\textwidth]{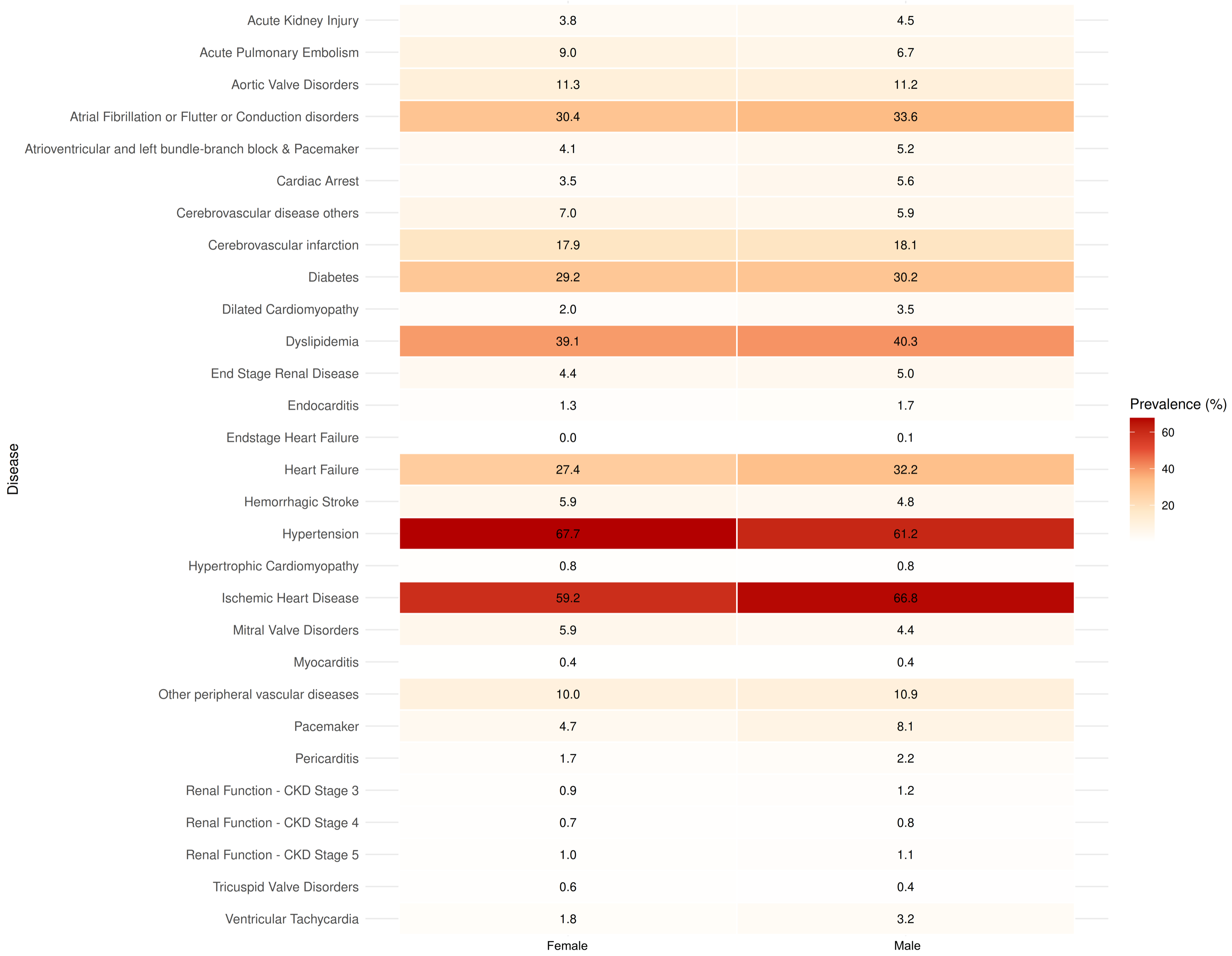}
  \caption{\textbf{Lifetime CMD event prevalence by sex} in the primary Danish cohort. Each cell is the percentage of women (Female) or men (Male) in the primary Danish cohort with at least one recorded event of the disease during follow-up (denominators: 195,423 women and 307,969 men).}
  \label{sfig:sex-prevalence}
\end{figure}

\begin{figure}[ht]
  \centering
  \includegraphics[width=0.88\textwidth]{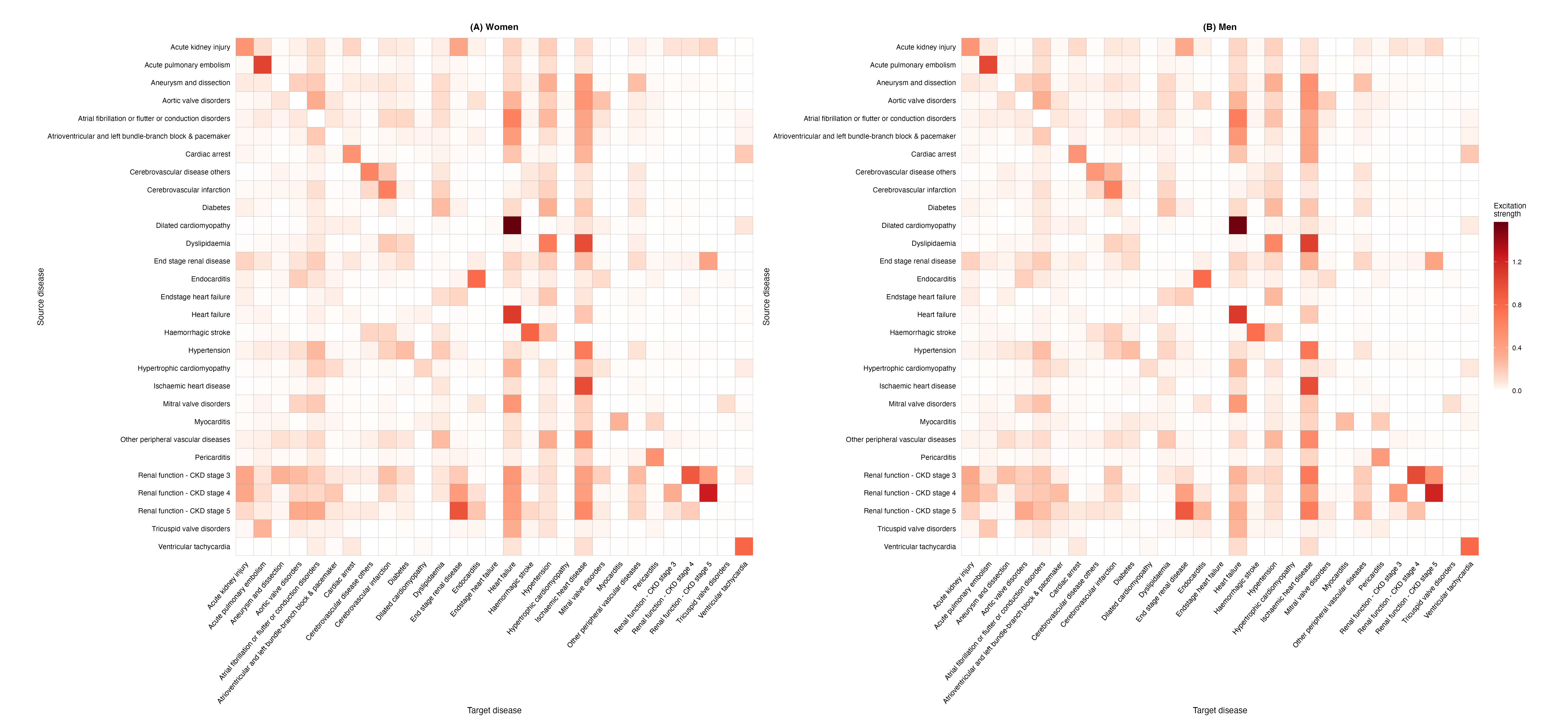}
  \caption{\textbf{Baseline excitation matrix for women (a) and men (b) (primary Danish cohort, CMD events).} Heatmap of the full $29 \times 29$ matrix of integrated excitation strengths estimated from the primary Danish cohort stratified by sex.}
  \label{sfig:ad-matrix-sex}
\end{figure}

\clearpage
\clearpage\section*{Supplementary Tables}

\supptablesize
\begin{longtable}{p{4.3cm}p{3.8cm}p{3.8cm}c}
  \caption{Complete cardiometabolic disease and risk factor definitions used in the Danish National Patient Register (DNPR) and UK Biobank (UKB). \textsuperscript{a}Procedure codes: OPCS-4 used by UKB; NOMESCO used by DNPR. \textsuperscript{b}Ascertainment category: 1 = chronic single-onset (index diagnosis only); 2 = chronic with re-exacerbation (each hospitalisation as primary diagnosis included); 3 = episodic (all occurrences included).}
  \label{stab:disease-defs} \\
  \toprule
  Disease / Risk factor & ICD-10 & Procedural\ codes\textsuperscript{a} & Cat.\textsuperscript{b} \\
  \midrule
  \endfirsthead
  \multicolumn{4}{l}{\small\textit{\ldots continued}} \\[2pt]
  \toprule
  Disease / Risk factor & ICD-10 & Procedural\ codes\textsuperscript{a} & Cat.\textsuperscript{b} \\
  \midrule
  \endhead
  \midrule
  \multicolumn{4}{r}{\small\textit{Continued\ldots}} \\
  \endfoot
  \bottomrule
  \endlastfoot
  \multicolumn{4}{l}{\textit{\textbf{CMD group (29 cardiometabolic diseases)}}} \\[3pt]
  Acute kidney injury          & N17                                  & & 3 \\
  Acute pulmonary embolism     & I26, I27                             & & 3 \\
  Aneurysm \& dissection       & I71, I72                             & & 1 \\
  Aortic valve disorders       & I35                                  & OPCS-4: K26, K33.4, K30.2; NOMESCO: FMA, FMC00, FMD10 & 1 \\
  Atrial fibrillation/flutter/conduction disorders & I48, I45    & & 1 \\
  Atrioventricular and left bundle-branch block \& pacemaker & I44                          & OPCS-4: K60, K61; NOMESCO: FPE, FPF & 1 \\
  Cardiac arrest               & I46, I49.0                           & OPCS-4: X50.3, X50.4, X50.9; NOMESCO: FXA20, FPC00, FXW96 & 3 \\
  Cerebrovascular infarction   & I63                                  & & 3 \\
  Cerebrovascular disease (other) & I65--I68, G45                    & & 3 \\
  Diabetes                     & E10, E11, E13.2--E13.8               & & 1 \\
  Dilated cardiomyopathy       & I42.0                                & & 1 \\
  Dyslipidaemia                & E78.0--E78.5                         & & 1 \\
  End stage renal disease      & N18.0, Z99.2                         & OPCS-4: M01, X40.1--X40.6 (both registries); NOMESCO: KAS10, KAS20, TJA10, TJA33, XKD00, XKD10, TJA33, TJA33 & 1 \\
  End-stage heart failure      &      & OPCS-4: K01, K02 (both registries); NOMESCO: FQB, FQA & 1 \\
  Endocarditis                 & I33, I38, I39                        & & 3 \\
  Heart failure                & I50, I11.0                           & & 2 \\
  Haemorrhagic stroke          & I60--I62                             & & 3 \\
  Hypertension                 & I10--I14                             & & 1 \\
  Hypertrophic cardiomyopathy  & I42.1, I42.2                         & & 1 \\
  Ischaemic heart disease      & I20--I25                             & OPCS-4: K40--K47, K49, K50, K75; NOMESCO: FNA, FNB, FNC, FND, FNG02, FNG96, FNW98, FNG05 & 2 \\
  Mitral valve disorders       & I34                                  & OPCS-4: K25, K34.1, K30.1; NOMESCO: FKA, FKB10, FKD00 & 1 \\
  Myocarditis                  & I40, I41, I51.4                      & & 3 \\
  Other peripheral vascular diseases & I73                           & & 1 \\
  Pericarditis                 & I30, I31, I32                        & & 3 \\
  Renal function - CKD stage~3 & N18.3                                & & 1 \\
  Renal function - CKD stage~4 & N18.4                                & & 1 \\
  Renal function - CKD stage~5 & N18.5                                & & 1 \\
  Tricuspid valve disorders    & I36                                  & OPCS-4: K27, K34.2, K30.3; NOMESCO: FGA, FGC10, FGE10 & 1 \\
  Ventricular tachycardia      & I47.2                                & & 3 \\[5pt]
  \multicolumn{4}{l}{\textit{\textbf{RISK group (38 risk / comorbid conditions)}}} \\[3pt]
  CKD stage~2                  & N18.2                                & & 1 \\
  Atherosclerosis              & I70                                  & & 1 \\
  Amyloidosis                  & E85                                  & & 1 \\
  Sepsis                       & A40, A41, R65.2                      & & 3 \\
  Nutritional anaemias         & D50--D53                             & & 1 \\
  Haemolytic anaemias          & D55--D59                             & & 1 \\
  Aplastic \& other anaemias   & D60--D64                             & & 1 \\
  Coagulation defects, purpura \& haemorrhagic conditions & D65--D69 & & 1 \\
  Rheumatic heart disease      & I01, I05--I09                        & & 1 \\
  Secondary hypertension       & I15                                  & & 1 \\
  Alcoholic cardiomyopathy     & I42.6                                & & 1 \\
  Cardiomyopathy (other classified diseases) & I43                   & & 1 \\
  Other heart disorders (other classified diseases) & I52             & & 1 \\
  Arterial \& capillary diseases & I74--I79                          & & 2 \\
  Deep vein thrombosis         & I81, I82                             & & 3 \\
  Hypotension                  & I95                                  & & 3 \\
  Postprocedural circulatory complications & I97                     & & 2 \\
  Mental, behavioural \& neurodevelopmental disorders & F01--F99     & & 1 \\
  Neurological disorders       & G00--G09, G10--G14, G20--G26, G30--G32, G35--G37, G40--G47, G60--G65, G70--G73, G80, G89--G99 & & 1 \\
  Influenza                    & J09--J11                             & & 3 \\
  Pneumonia                    & J12--J18, J20--J22                   & & 3 \\
  COPD                         & J40--J44                             & & 2 \\
  Obstructive syndrome (asthma / bronchiectasis) & J45, J47          & & 1 \\
  Severe pulmonary conditions  & J80--J84, J90--J91, J96              & & 2 \\
  Urinary tract infection      & N10, N39                             & & 3 \\
  Pregnancy-related complications & O03, O10--O16, O24               & & 1 \\
  Congenital cardiovascular malformations & Q20--Q26                 & & 1 \\
  Solid tumour (without metastasis) & C00--C75, C7A, C7B             & & 1 \\
  Metastatic tumour            & C77--C79                             & & 1 \\
  Lymphoid \& haematopoietic malignancies & C81--C96                 & & 1 \\
  Liver disease                & K70--K77, B18                        & & 1 \\
  Hemiplegia / paraplegia      & G81--G83                             & & 1 \\
  Hypothyroidism               & E00--E03                             & & 1 \\
  Dysthyroidism                & E06                                  & & 1 \\
  Peptic ulcer disease         & K25--K28                             & & 1 \\
  Rheumatic disease            & M05--M06, M30--M36                   & & 1 \\
  Hyperthyroidism              & E05                                  & & 3 \\
  Fluid \& electrolyte disorders & E86--E87                          & & 3 \\
\end{longtable}
\normalsize

\clearpage
\begin{table}[ht]
\centering
\caption{\textbf{Hyperparameter grid search results} (primary Danish Cohort, CMD events).
Fixed parameters: $L=10$, $w=12$, $M=120$, $\rho=0.5$, outer iterations $=10$, inner iterations $=8$, number of parameters $=8439$. 
Test metrics are used for model selection. Bold, selected hyperparameter combination.}
\label{stab:grid-search}
\supptablesize
\begin{adjustbox}{max width=\linewidth}
\begin{tabular}{ccrrrr}
\toprule
$\alpha_S$ & $\alpha_{GS}$ & test BIC & test LogLik & train BIC & train LogLik \\
\midrule
\textbf{100} & \textbf{50}  & \textbf{2764994} & \textbf{-1330567} & \textbf{6287401} & \textbf{-3088227} \\
10  & 50  & 2764996 & -1330568 & 6287415 & -3088234 \\
10  & 100 & 2764997 & -1330569 & 6287395 & -3088224 \\
1   & 100 & 2765068 & -1330604 & 6287548 & -3088300 \\
50  & 50  & 2765074 & -1330607 & 6287574 & -3088313 \\
100 & 1   & 2765089 & -1330615 & 6287597 & -3088325 \\
1   & 250 & 2765118 & -1330629 & 6287660 & -3088357 \\
1   & 50  & 2765165 & -1330653 & 6287775 & -3088414 \\
1   & 1   & 2765174 & -1330657 & 6287752 & -3088402 \\
50  & 100 & 2765195 & -1330668 & 6287856 & -3088454 \\
50  & 1   & 2765222 & -1330681 & 6287880 & -3088466 \\
100 & 250 & 2765223 & -1330682 & 6287899 & -3088476 \\
100 & 10  & 2765252 & -1330696 & 6287987 & -3088520 \\
50  & 250 & 2765256 & -1330698 & 6287964 & -3088508 \\
50  & 10  & 2765264 & -1330702 & 6288009 & -3088531 \\
10  & 10  & 2765297 & -1330719 & 6288066 & -3088559 \\
100 & 100 & 2765298 & -1330719 & 6288088 & -3088571 \\
10  & 250 & 2765311 & -1330726 & 6288116 & -3088585 \\
10  & 1   & 2765410 & -1330776 & 6288294 & -3088674 \\
1   & 10  & 2765507 & -1330824 & 6288541 & -3088797 \\
\bottomrule
\end{tabular}
\end{adjustbox}
\end{table}

\begin{table}[ht]
  \centering
  \caption{\textbf{Primary simulation results at analytical scale.}
    Simulated sequences: $N = 500{,}000$; $T_{\max} = 480$~months;
    $N_{\max} = 120$ events; landmarks $[0,6,12,24,36,60,90,120]$~months;
    $w = 12$~months; imposed sparsity 30\%.}
  \label{tab:sim-primary}
  \supptablesize
  \begin{adjustbox}{max width=\linewidth}
\begin{tabular}{lccccccc}
    \toprule
    $D$ &
    \shortstack{True\\sparsity} &
    \shortstack{Learned\\sparsity} &
    Precision & Recall & F1 &
    $e_\mu$ & $e_\Phi$ \\
    \midrule
    29 & 36.9\% & 52.4\% & 1.000 & 0.753 & 0.859 & 0.033 & 0.0004 \\
    67 & 44.4\% & 57.7\% & 0.958 & 0.728 & 0.828 & 0.033 & 0.0001 \\
    \bottomrule
  \end{tabular}
\end{adjustbox}
\end{table}

\begin{table}[ht]
  \centering
  \caption{\textbf{Sensitivity to network sparsity.}
    $D = 29$; $N = 500{,}000$; $T_{\max} = 480$~months;
    $N_{\max} = 120$ events; landmarks $[0,6,12,24,36,60,90,120]$~months;
    $w = 12$~months.True sparsity differs from the imposed value because the mask is sampled at random}
  \label{tab:sim-sparsity}
  \supptablesize
  \begin{adjustbox}{max width=\linewidth}
\begin{tabular}{cccccccc}
    \toprule
    \shortstack{Imposed\\sparsity} &
    \shortstack{True\\sparsity} &
    \shortstack{Learned\\sparsity} &
    Precision & Recall & F1 &
    $e_\mu$ & $e_\Phi$ \\
    \midrule
    70\% & 70.5\% & 71.9\% & 0.949 & 0.903 & 0.926 & 0.016 & 0.0002 \\
    50\% & 54.3\% & 60.5\% & 0.946 & 0.818 & 0.877 & 0.026 & 0.0003 \\
    30\% & 36.9\% & 52.4\% & 1.000 & 0.753 & 0.859 & 0.033 & 0.0004 \\
    \bottomrule
  \end{tabular}
\end{adjustbox}
\end{table}

\begin{table}[htbp]
\centering
\caption{Total number of events and \% of patients with CMD diseases in the Primary Danish cohort.}
\label{tab:danish_cmd_cohort}
\supptablesize
\begin{adjustbox}{max width=\linewidth}
\begin{tabular}{lrrr}
\hline
\textbf{Disease} & \textbf{N Events} & \textbf{N Patients} & \textbf{\% Patients} \\
\hline
Ischaemic heart disease & 3,071,597 & 325,419 & 64.68 \\
Diabetes & 1,422,246 & 157,210 & 31.24 \\
Hypertension & 1,279,878 & 331,582 & 65.90 \\
Atrial fibrillation/flutter/conduction disorders & 1,101,862 & 175,348 & 34.85 \\
Heart failure & 715,189 & 164,382 & 32.67 \\
Dyslipidaemia & 485,961 & 206,599 & 41.06 \\
Aortic valve disorders & 297,665 & 61,897 & 12.30 \\
Cerebrovascular infarction & 268,079 & 96,621 & 19.20 \\
Other peripheral vascular diseases & 241,419 & 57,080 & 11.34 \\
End stage renal disease & 185,035 & 25,467 & 5.06 \\
Aneurysm and dissection & 162,226 & 36,593 & 7.27 \\
Acute pulmonary embolism & 123,395 & 41,539 & 8.26 \\
Mitral valve disorders & 98,250 & 27,114 & 5.39 \\
Haemorrhagic stroke & 94,950 & 28,523 & 5.67 \\
Cerebrovascular disease (other) & 90,828 & 33,115 & 6.58 \\
Atrioventricular and left bundle-branch block \& pacemaker & 71,075 & 27,264 & 5.42 \\
Cardiac arrest & 50,303 & 26,727 & 5.31 \\
Dilated cardiomyopathy & 48,507 & 15,630 & 3.11 \\
Acute kidney injury & 44,703 & 23,758 & 4.72 \\
Ventricular tachycardia & 43,965 & 14,068 & 2.80 \\
Renal function - CKD stage 5 & 40,285 & 6,035 & 1.20 \\
Endocarditis & 34,579 & 8,769 & 1.74 \\
Pericarditis & 26,407 & 10,434 & 2.07 \\
Hypertrophic cardiomyopathy & 16,686 & 4,360 & 0.87 \\
Renal function - CKD stage 3 & 12,823 & 6,241 & 1.24 \\
Renal function - CKD stage 4 & 11,226 & 4,924 & 0.98 \\
Tricuspid valve disorders & 5,423 & 2,883 & 0.57 \\
Myocarditis & 3,464 & 2,106 & 0.42 \\
End-stage heart failure & 625 & 440 & 0.09 \\
\hline
\end{tabular}
\end{adjustbox}
\end{table}

\begin{table}[htb]
\centering
\caption{Directed Granger-causal relationships supported by the literature.}
\label{tab:top10-literature}
\supptablesize
\begin{adjustbox}{max width=\linewidth}
\begin{tabular}{ll}
\toprule
Directed relationship & Literature \\
\midrule
Dilated cardiomyopathy $\to$ Heart failure & \cite{S4,S5,S6} \\
CKD Stage~4 $\to$ CKD Stage~5 & \cite{S7} \\
Heart failure $\to$ Heart failure & \cite{S8,S9} \\
CKD Stage~3 $\to$ CKD Stage~4 & \cite{S7} \\
Acute pulmonary embolism $\to$ Acute pulmonary embolism & \cite{S10,S11} \\
Dyslipidaemia $\to$ Ischaemic heart disease & \cite{S12} \\
Ischaemic heart disease $\to$ Ischaemic heart disease & \cite{S13,S14} \\
CKD Stage~5 $\to$ End stage renal disease & \cite{S7,S15} \\
Haemorrhagic stroke $\to$ Haemorrhagic stroke & \cite{S16,S17} \\
Ventricular tachycardia $\to$ Ventricular tachycardia & \cite{S18,S19} \\
\bottomrule
\end{tabular}
\end{adjustbox}
\vspace{1mm}
\begin{minipage}{0.9\linewidth}
\scriptsize
\textit{Note.} CKD stage 3/4/5 refers to Renal Function - CKD 3, 4, and 5, respectively.
\end{minipage}
\end{table}

\begin{table}[htb]
  \centering
  \caption{Weighted in- and out-degree centrality for all 29 CMD events in the primary Danish cohort with CMD events. In-Deg and Out-Deg: number of non-zero incoming/outgoing directed edges. Weighted In / Out: sum of the strengths for all incoming (respectively outgoing) edges. Centrality: mean of weighted in- and out-degree. Self-Loop: self-excitation term ($\phi_{dd}$). Sorted by descending centrality.}
  \label{stab:centrality}
  \supptablesize
  \begin{adjustbox}{max width=\linewidth}
\begin{tabular}{lcccccc}
    \toprule
    Disease & Centrality & Wtd In & Wtd Out & Self-Loop & In-Deg & Out-Deg \\
    \midrule
    Ischaemic Heart Disease            & 5.09 & 8.82 & 1.37 & 0.98 & 20 & 28 \\
    Heart Failure                      & 4.72 & 7.84 & 1.61 & 1.10 & 27 & 28 \\
    CKD Stage~5                        & 3.25 & 2.43 & 4.06 & 0.00 & 24 & 21 \\
    CKD Stage~4                        & 3.13 & 1.48 & 4.78 & 0.00 & 26 & 21 \\
    Hypertension                       & 3.08 & 3.98 & 2.18 & 0.00 & 25 & 27 \\
    CKD Stage~3                        & 2.91 & 0.77 & 5.04 & 0.00 & 23 & 22 \\
    Atrial fibrillation/flutter/conduction disorders   & 2.79 & 3.36 & 2.22 & 0.00 & 27 & 27 \\
    End stage renal disease           & 2.29 & 2.47 & 2.11 & 0.00 & 27 & 27 \\
    Acute Kidney Injury                & 2.20 & 2.08 & 2.32 & 0.51 & 27 & 28 \\
    Dyslipidaemia                      & 2.06 & 1.89 & 2.24 & 0.00 & 23 & 26 \\
    Cerebrovascular Infarction         & 2.05 & 2.52 & 1.59 & 0.65 & 23 & 26 \\
    Aortic Valve Disorders             & 2.03 & 1.87 & 2.19 & 0.00 & 27 & 26 \\
    Acute Pulmonary Embolism           & 1.93 & 2.23 & 1.63 & 1.03 & 25 & 27 \\
    Other Peripheral Vascular Diseases & 1.78 & 1.61 & 1.95 & 0.00 & 24 & 28 \\
    Endocarditis                       & 1.57 & 1.54 & 1.60 & 0.79 & 27 & 25 \\
    Aneurysm \& Dissection             & 1.54 & 0.91 & 2.17 & 0.00 & 27 & 26 \\
    Haemorrhagic Stroke                & 1.50 & 1.47 & 1.53 & 0.81 & 19 & 26 \\
    Cardiac Arrest                     & 1.45 & 1.34 & 1.55 & 0.51 & 25 & 29 \\
    Diabetes                           & 1.28 & 1.29 & 1.27 & 0.00 & 23 & 24 \\
    Pacemaker              & 1.28 & 1.00 & 1.55 & 0.00 & 27 & 28 \\
    Cerebrovascular Disease (other)    & 1.27 & 1.19 & 1.35 & 0.57 & 20 & 24 \\
    Ventricular Tachycardia            & 1.25 & 1.34 & 1.16 & 0.80 & 13 & 25 \\
    Dilated Cardiomyopathy             & 1.21 & 0.35 & 2.06 & 0.00 & 24 & 21 \\
    Mitral Valve Disorders             & 1.18 & 0.90 & 1.46 & 0.00 & 25 & 27 \\
    Pericarditis                       & 0.99 & 0.92 & 1.06 & 0.50 & 27 & 27 \\
    Myocarditis                        & 0.70 & 0.33 & 1.07 & 0.27 & 27 & 17 \\
    Hypertrophic Cardiomyopathy        & 0.69 & 0.12 & 1.27 & 0.00 & 27 & 18 \\
    Tricuspid Valve Disorders          & 0.63 & 0.15 & 1.10 & 0.00 & 21 & 11 \\
    End-stage heart failure            & 0.39 & 0.02 & 0.76 & 0.00 & 15 &  5 \\
    \bottomrule
  \end{tabular}
\end{adjustbox}
\vspace{1mm}
\begin{minipage}{0.9\linewidth}
\scriptsize
\textit{Note.} Pacemaker refers to atrioventricular and left bundle-branch block \& pacemaker. CKD stage 3/4/5 refers to Renal Function - CKD 3, 4, and 5, respectively.
\end{minipage}
\end{table}

\begin{table}[ht]
  \centering
  \caption{Top 40 (95-th percentile) largest differences between source and target diseases between the baseline network and the risk-factor-adjusted network (CMD-to-CMD submatrix). Sorted by absolute difference (descending).}
  \label{tab:top_differences}
  \supptablesize
  \begin{adjustbox}{max width=\linewidth}
\begin{tabular}{cllr}
    \toprule
    Rank & Source Disease & Target Disease & Difference \\
    \midrule
1  & CKD Stage 5 & Ischaemic Heart Disease & -0.420536 \\
2  & Other peripheral vascular diseases & Ischaemic Heart Disease & -0.323005 \\
3  & CKD Stage 3 & Heart Failure & -0.275585 \\
4  & Dyslipidaemia & Ischaemic Heart Disease & -0.274925 \\
5  & CKD Stage 5 & Heart Failure & -0.265684 \\
6  & CKD Stage 5 & End Stage Renal Disease & -0.253829 \\
7  & Aneurysm and dissection & Ischaemic Heart Disease & -0.249309 \\
8  & End Stage Renal Disease & Ischaemic Heart Disease & -0.220337 \\
9  & CKD Stage 5 & Atrial fibrillation/flutter/conduction disorders & -0.212985 \\
10 & Acute Pulmonary Embolism & Acute Pulmonary Embolism & -0.208123 \\
11 & Hypertension & Ischaemic Heart Disease & -0.192725 \\
12 & Acute Kidney Injury & Acute Kidney Injury & -0.180351 \\
13 & Haemorrhagic Stroke & Haemorrhagic Stroke & -0.178542 \\
14 & Cerebrovascular infarction & Cerebrovascular infarction & -0.178378 \\
15 & Aortic Valve Disorders & Ischaemic Heart Disease & -0.173929 \\
16 & Heart Failure & Heart Failure & -0.171770 \\
17 & Atrial fibrillation/flutter/conduction disorders & Heart Failure & -0.161969 \\
18 & Atrial fibrillation/flutter/conduction disorders & Ischaemic Heart Disease & -0.161097 \\
19 & Other peripheral vascular diseases & Hypertension & -0.155642 \\
20 & CKD Stage 3 & Ischaemic Heart Disease & -0.144029 \\
21 & CKD Stage 4 & Acute Kidney Injury & -0.134221 \\
22 & Acute Kidney Injury & Heart Failure & -0.131660 \\
23 & End Stage Renal Disease & Hypertension & -0.131626 \\
24 & Endocarditis & Endocarditis & -0.131333 \\
25 & Dyslipidaemia & Hypertension & -0.130664 \\
26 & CKD Stage 5 & Other peripheral vascular diseases & -0.126243 \\
27 & End Stage Renal Disease & Atrial fibrillation/flutter/conduction disorders & -0.125818 \\
28 & Acute Kidney Injury & End Stage Renal Disease & -0.125129 \\
29 & CKD Stage 5 & Aortic Valve Disorders & -0.124767 \\
30 & CKD Stage 4 & CKD Stage 5 & -0.124443 \\
31 & Aneurysm and dissection & Hypertension & -0.122490 \\
32 & Acute Kidney Injury & Hypertension & -0.121520 \\
33 & Pacemaker & Ischaemic Heart Disease & -0.111530 \\
34 & Dilated Cardiomyopathy & Heart Failure & -0.109952 \\
35 & CKD Stage 4 & Heart Failure & -0.109567 \\
36 & Aneurysm and dissection & Other peripheral vascular diseases & -0.108611 \\
37 & End Stage Renal Disease & Heart Failure & -0.108171 \\
38 & Ischaemic Heart Disease & Ischaemic Heart Disease & -0.107204 \\
39 & End Stage Renal Disease & CKD Stage 5 & -0.104128 \\
40 & Cerebrovascular disease (other) & Cerebrovascular disease (other) & -0.104088 \\
    \bottomrule
  \end{tabular}
\end{adjustbox}
  \vspace{1mm}
\begin{minipage}{0.9\linewidth}
\scriptsize
\textit{Note.} Pacemaker refers to atrioventricular and left bundle-branch block \& pacemaker. CKD stage 3/4/5 refers to Renal Function - CKD 3, 4, and 5, respectively.
\end{minipage}
\end{table}

\begin{table}[ht]
  \centering
  \caption{Main shared risk factor for each substantially altered disease-to-disease pair (baseline vs risk-factor-adjusted). Pairs are ordered by $|\Delta|$ (descending). The top shared risk factor is defined by the lowest average rank score. \\$\Delta = |\Delta|$, S = score, R$_1$/R$_2$ = ranks, E$_1$/E$_2$ = effects.}
  \label{tab:confounder-ranking}
  \supptablesize
  \setlength{\tabcolsep}{3pt}
  \begin{adjustbox}{max width=\linewidth}
\begin{tabular}{p{3.8cm} p{3.8cm} p{3.8cm} c c c c c c}
    \toprule
    Disease 1 & Disease 2 & Shared risk factor & $\Delta$ & S & R$_1$ & R$_2$ & E$_1$ & E$_2$ \\
    \midrule
    CKD Stage 5 & Ischaemic heart disease & CKD Stage 2 & 0.42 & 3.00 & 2 & 4 & 0.066 & 0.256 \\
    Other peripheral vascular diseases & Ischaemic heart disease & Atherosclerosis & 0.32 & 1.00 & 1 & 1 & 0.325 & 0.331 \\
    CKD Stage 3 & Heart failure & CKD Stage 2 & 0.28 & 2.00 & 1 & 3 & 0.449 & 0.258 \\
    Dyslipidaemia & Ischaemic heart disease & Any solid tumour without metastasis & 0.27 & 2.00 & 1 & 3 & 0.137 & 0.260 \\
    CKD Stage 5 & Heart failure & Amyloidosis & 0.27 & 2.50 & 1 & 4 & 0.135 & 0.233 \\
    CKD Stage 5 & End stage renal disease & Amyloidosis & 0.25 & 1.00 & 1 & 1 & 0.135 & 0.289 \\
    Aneurysm and dissection & Ischaemic heart disease & Atherosclerosis & 0.25 & 1.50 & 2 & 1 & 0.054 & 0.331 \\
    End stage renal disease & Ischaemic heart disease & Other heart disorders & 0.22 & 5.00 & 8 & 2 & 0.036 & 0.309 \\     CKD Stage 5 & AF/Flutter/CD & CKD Stage 2 & 0.21 & 1.50 & 2 & 1 & 0.066 & 0.238 \\
    Acute pulmonary embolism & Acute pulmonary embolism & CKD Stage 2 & 0.21 & 1.00 & 1 & 1 & 0.177 & 0.177 \\
    Hypertension & Ischaemic heart disease & Any solid tumour without metastasis & 0.19 & 2.00 & 1 & 3 & 0.224 & 0.260 \\
    Acute kidney injury & Acute kidney injury & Amyloidosis & 0.18 & 1.00 & 1 & 1 & 0.128 & 0.128 \\
    Haemorrhagic stroke & Haemorrhagic stroke & Cardiomyopathy (others) & 0.18 & 1.00 & 1 & 1 & 0.028 & 0.028 \\     Cerebrovascular infarction & Cerebrovascular infarction & Neurological disorders & 0.18 & 1.00 & 1 & 1 & 0.090 & 0.090 \\
    Aortic valve disorders & Ischaemic heart disease & CKD Stage 2 & 0.17 & 3.50 & 3 & 4 & 0.103 & 0.256 \\
    Heart failure & Heart failure & Alcoholic cardiomyopathy & 0.17 & 1.00 & 1 & 1 & 0.396 & 0.396 \\
    AF/Flutter/CD & Heart failure & CKD Stage 2 & 0.16 & 2.00 & 1 & 3 & 0.238 & 0.258 \\
    AF/Flutter/CD & Ischaemic heart disease & Any solid tumour without metastasis & 0.16 & 2.50 & 2 & 3 & 0.131 & 0.260 \\
    Other peripheral vascular diseases & Hypertension & Any solid tumour without metastasis & 0.16 & 3.50 & 6 & 1 & 0.037 & 0.224 \\
    CKD Stage 3 & Ischaemic heart disease & CKD Stage 2 & 0.14 & 2.50 & 1 & 4 & 0.449 & 0.256 \\
    CKD Stage 4 & Acute kidney injury & CKD Stage 2 & 0.13 & 2.50 & 1 & 4 & 0.369 & 0.052 \\
    Acute kidney injury & Heart failure & Amyloidosis & 0.13 & 2.50 & 1 & 4 & 0.128 & 0.233 \\
    End stage renal disease & Hypertension & Any solid tumour without metastasis & 0.13 & 6.00 & 11 & 1 & 0.023 & 0.224 \\
    Endocarditis & Endocarditis & Rheumatic heart disease & 0.13 & 1.00 & 1 & 1 & 0.042 & 0.042 \\
    Dyslipidaemia & Hypertension & Any solid tumour without metastasis & 0.13 & 1.00 & 1 & 1 & 0.137 & 0.224 \\
    CKD Stage 5 & Other peripheral vascular diseases & Secondary hypertension & 0.13 & 4.00 & 3 & 5 & 0.036 & 0.038 \\
    End stage renal disease &AF/Flutter/CD & CKD Stage 2 & 0.13 & 3.50 & 6 & 1 & 0.042 & 0.238 \\
    Acute kidney injury & End stage renal disease & Amyloidosis & 0.13 & 1.00 & 1 & 1 & 0.128 & 0.289 \\
    CKD Stage 5 & Aortic valve disorders & CKD Stage 2 & 0.12 & 2.50 & 2 & 3 & 0.066 & 0.103 \\
    CKD Stage 4 & CKD Stage 5 & CKD Stage 2 & 0.12 & 1.50 & 1 & 2 & 0.369 & 0.066 \\
    Aneurysm and dissection & Hypertension & Any solid tumour without metastasis & 0.12 & 3.00 & 5 & 1 & 0.033 & 0.224 \\
    Acute kidney injury & Hypertension & Amyloidosis & 0.12 & 6.50 & 1 & 12 & 0.128 & 0.089 \\
    Pacemaker & Ischaemic heart disease & CKD Stage 2 & 0.11 & 2.50 & 1 & 4 & 0.112 & 0.256 \\
    Dilated cardiomyopathy & Heart failure & Alcoholic cardiomyopathy & 0.11 & 1.00 & 1 & 1 & 0.205 & 0.396 \\
    CKD Stage 4 & Heart failure & Cardiomyopathy (others) & 0.11 & 2.00 & 2 & 2 & 0.027 & 0.305 \\     Aneurysm and dissection & Other peripheral vascular diseases & Atherosclerosis & 0.11 & 1.50 & 2 & 1 & 0.054 & 0.325 \\
    End stage renal disease & Heart failure & Amyloidosis & 0.11 & 2.50 & 1 & 4 & 0.289 & 0.233 \\
    Ischaemic heart disease & Ischaemic heart disease & Atherosclerosis & 0.11 & 1.00 & 1 & 1 & 0.331 & 0.331 \\
    End stage renal disease & CKD Stage 5 & Amyloidosis & 0.10 & 1.00 & 1 & 1 & 0.289 & 0.135 \\
    Cerebrovascular disease (other) & Cerebrovascular disease (other) & Neurological disorders & 0.10 & 1.00 & 1 & 1 & 0.066 & 0.066 \\
    \bottomrule
  \end{tabular}
\end{adjustbox}
  \vspace{1mm}
\begin{minipage}{0.9\linewidth}
\scriptsize
\textit{Note.} Pacemaker refers to atrioventricular and left bundle-branch block \& pacemaker. CKD stage 3/4/5 refers to Renal Function - CKD 3, 4, and 5, respectively. AF/Flutter/CD refers to Atrial fibrillation/flutter/conduction disorders
\end{minipage}
\end{table}

\begin{table}[htb]
\centering
\caption{Cross-country edge comparison. Upper panel: edges present in the Danish network but absent in UK Biobank (70 total; ten strongest shown), ordered by Danish excitation strength. Middle panel: edges present in UK Biobank but absent in Denmark (57 total; ten strongest shown), ordered by UK Biobank excitation strength. Lower panel: the ten most rank-discordant edges present in both cohorts (625 total), ordered by absolute rank difference.}
\label{stab:cross-country-excl}
\supptablesize
\begin{adjustbox}{max width=\linewidth}
\begin{tabular}{p{10cm}c}
  \toprule
  \multicolumn{2}{c}{\textbf{DNPR-exclusive edges (present in Danish, absent in UK Biobank)}} \\
  \midrule
  Directed relationship & DNPR strength \\
  \midrule
  End-stage heart failure $\to$ End stage renal disease & 0.160 \\
  CKD Stage~4 $\to$ Hypertension & 0.096 \\
  CKD Stage~5 $\to$ Hypertension & 0.080 \\
  Aortic valve disorders $\to$ Pacemaker & 0.073 \\
  CKD Stage~4 $\to$ Diabetes & 0.055 \\
  End stage renal disease $\to$ Endocarditis & 0.050 \\
  End stage heart failure $\to$ Aneurysm and dissection & 0.048 \\
  Tricuspid valve disorders $\to$ Pacemaker & 0.044 \\
  Conduction disorders \& pacemaker $\to$ Ischaemic heart disease & 0.043 \\
  Conduction disorders \& pacemaker $\to$ Heart failure & 0.038 \\
  \bottomrule
\end{tabular}
\end{adjustbox}
 
\vspace{1em}
 
\begin{adjustbox}{max width=\linewidth}
\begin{tabular}{p{10cm}c}
  \toprule
  \multicolumn{2}{c}{\textbf{UK Biobank-exclusive edges (present in UK Biobank, absent in DNPR)}} \\
  \midrule
  Directed relationship & UKB strength \\
  \midrule
  Tricuspid valve disorders $\to$ CKD Stage~3 & 0.109 \\
  End-stage heart failure $\to$ Diabetes & 0.088 \\
  End-stage heart failure $\to$ Cerebrovascular infarction & 0.070 \\
  Tricuspid valve disorders $\to$ Aneurysm and dissection & 0.048 \\
  Ventricular tachycardia $\to$ Acute kidney injury & 0.046 \\
  Cardiac arrest $\to$ Diabetes & 0.045 \\
  End-stage heart failure $\to$ Heart failure & 0.031 \\
  End-stage heart failure $\to$ Pericarditis & 0.028 \\
  Ventricular tachycardia $\to$ Hypertension & 0.027 \\
  Pericarditis $\to$ Tricuspid valve disorders & 0.023 \\
  \bottomrule
\end{tabular}
\end{adjustbox}
 
\vspace{1em}
 
\begin{adjustbox}{max width=\linewidth}
\begin{tabular}{p{8.0cm}cccc}
  \toprule
  \multicolumn{5}{c}{\textbf{Most rank-discordant shared edges (present in both cohorts)}} \\
  \midrule
  Directed relationship & DNPR strength & DNPR rank & UKB strength & UKB rank \\
  \midrule
  CKD Stage~3 $\to$ End stage renal disease                              & 0.201 &  77 & 0.002 & 660 \\
  CKD Stage~4 $\to$ Endocarditis                                         & 0.049 & 227 & 0.001 & 675 \\
  Tricuspid valve disorders $\to$ Aortic valve disorders                  & 0.054 & 217 & 0.002 & 633 \\
  Atrial fibrillation/flutter/conduction disorders $\to$ CKD Stage~3                                  & 0.004 & 552 & 0.111 & 145 \\
  Dyslipidaemia $\to$ Acute kidney injury                                  & 0.005 & 536 & 0.115 & 138 \\
  Tricuspid valve disorders $\to$ Ventricular tachycardia                 & 0.003 & 582 & 0.089 & 170 \\
  Myocarditis $\to$ Other peripheral vascular diseases                    & 0.003 & 598 & 0.071 & 202 \\
  Pacemaker $\to$ Heart failure                   & 0.456 &  28 & 0.018 & 394 \\
  Heart failure $\to$ Mitral valve disorders                              & 0.008 & 483 & 0.143 & 112 \\
  Diabetes $\to$ End stage renal disease                                  & 0.045 & 234 & 0.003 & 616 \\
  \bottomrule
\end{tabular}
\end{adjustbox}
  \vspace{1mm}
\begin{minipage}{0.9\linewidth}
\scriptsize
\textit{Note.} Pacemaker refers to atrioventricular and left bundle-branch block \& pacemaker. CKD stage 3/4/5 refers to Renal Function - CKD 3, 4, and 5, respectively.
\end{minipage}
\end{table}

\begin{table}[htb]
\centering
\caption{Directed disease relationships whose excitation strength increases from females to males in the Danish baseline network (Primary Danish cohort, CMD events).}
\label{tab:sex_increase_male}
\supptablesize
\begin{adjustbox}{max width=\linewidth}
\begin{tabular}{lcccc}
\toprule
Directed relationship & Female & Male & $\Delta$ Absolute & $\Delta$ \% \\
\midrule
CKD Stage~3 $\to$ Ischaemic heart disease & 0.4175 & 0.6862 & 0.2687 & 64\% \\
CKD Stage~4 $\to$ CKD Stage~3 & 0.3289 & 0.4611 & 0.1322 & 40\% \\
CKD Stage~5 $\to$ Other peripheral vascular diseases & 0.1464 & 0.2564 & 0.1099 & 75\% \\
Cardiac arrest $\to$ Ischaemic heart disease & 0.2867 & 0.3797 & 0.0931 & 32\% \\
CKD Stage~4 $\to$ Acute pulmonary embolism & 0.1065 & 0.1976 & 0.0911 & 86\% \\
CKD Stage~3 $\to$ CKD Stage~4 & 0.9030 & 0.9934 & 0.0904 & 10\% \\
CKD Stage~5 $\to$ Ischaemic heart disease & 0.5810 & 0.6661 & 0.0852 & 15\% \\
Cerebrovascular disease (other) $\to$ Cerebrovascular infarction & 0.1940 & 0.2748 & 0.0807 & 42\% \\
CKD Stage~3 $\to$ CKD Stage~5 & 0.4389 & 0.5175 & 0.0786 & 18\% \\
Dyslipidaemia $\to$ Ischaemic heart disease & 0.9912 & 1.0681 & 0.0769 & 8\% \\
\bottomrule
\end{tabular}
\end{adjustbox}
  \vspace{1mm}
\begin{minipage}{0.9\linewidth}
\scriptsize
\textit{Note.} CKD stage 3/4/5 refers to Renal Function - CKD 3, 4, and 5, respectively.
\end{minipage}
\end{table}

\begin{table}[htb]
\centering
\caption{Directed disease relationships whose excitation strength decreases from females to males in the Danish baseline network (Primary Danish cohort, CMD events).}
\label{tab:sex_decrease_male}
\supptablesize
\begin{adjustbox}{max width=\linewidth}
\begin{tabular}{lcccc}
\toprule
Directed relationship & Female & Male & $\Delta$ Absolute & $\Delta$ \% \\
\midrule
CKD Stage~4 $\to$ Heart failure & 0.4417 & 0.1955 & -0.2461 & -56\% \\
CKD Stage~3 $\to$ Heart failure & 0.4876 & 0.2929 & -0.1947 & -40\% \\
CKD Stage~3 $\to$ Mitral valve disorders & 0.1700 & 0.0013 & -0.1687 & -99\% \\
Cerebrovascular disease (other) $\to$ Cerebrovascular disease (other) & 0.6151 & 0.4807 & -0.1344 & -22\% \\
CKD Stage~5 $\to$ Atrial fibrillation/flutter/conduction disorders & 0.3509 & 0.2427 & -0.1082 & -31\% \\
CKD Stage~5 $\to$ Haemorrhagic stroke & 0.1351 & 0.0309 & -0.1042 & -77\% \\
Hypertrophic cardiomyopathy $\to$ Ischaemic heart disease & 0.1952 & 0.0937 & -0.1014 & -52\% \\
CKD Stage~3 $\to$ Diabetes & 0.1122 & 0.0129 & -0.0993 & -89\% \\
CKD Stage~5 $\to$ Heart failure & 0.4213 & 0.3256 & -0.0957 & -23\% \\
Tricuspid valve disorders $\to$ Acute pulmonary embolism & 0.2916 & 0.2030 & -0.0886 & -30\% \\
\bottomrule
\end{tabular}
\end{adjustbox}
  \vspace{1mm}
\begin{minipage}{0.9\linewidth}
\scriptsize
\textit{Note.} CKD stage 3/4/5 refers to Renal Function - CKD 3, 4, and 5, respectively.
\end{minipage}
\end{table}

\clearpage
\clearpage\section*{Supplementary Notes}

\refstepcounter{section}\section*{Supplementary Note \thesection: Model specification: multivariate Hawkes point process with MLE-SGL}\label{supp:method1}
Disease progression dynamics were modelled using a multivariate Hawkes point process, a class of continuous-time temporal point processes in which the occurrence of an event increases the instantaneous probability of subsequent events.

\subsection*{1.1\quad Event sequence notation}

For each individual $p \in \{1, \ldots, N\}$, we observe a temporally ordered event sequence
\begin{equation}
S_p = \bigl\{(t_i^p,\, d_i^p)\bigr\}_{i=1}^{M_p}, \qquad t_1^p < t_2^p < \cdots < t_{M_p}^p \leq T_p,
\label{seq:def}
\end{equation}
where $t_i^p \in [0, T_p]$ is the age in months at the $i$-th event (origin: age 40~years; maximum: $T_p = 480$~months at age 80), $d_i^p \in \{1, \ldots, D\}$ is the event type, and $M_p$ is the total number of events for patient $p$. For the baseline analysis $D = 29$ (CMD events); for risk-factor-adjusted analyses $D = 67$ (CMD and RISK events). 

\subsection*{1.2\quad Conditional intensity function}
Each individual's event sequence is modelled as a realisation of a
$D$-dimensional Hawkes process. The conditional intensity of event type~$d$ at time~$t$ is:
\begin{equation}
  \lambda_d(t) = \mu_d + \sum_{d'=1}^{D} \int_0^t \phi_{dd'}(t - s)\, dN_{d'}(s),
  \label{eq:intensity}
\end{equation}
where $\mu_d > 0$ is the baseline (spontaneous) event rate for disease $d$, $N_{d'}(s)$ is the counting process for disease $d'$, and $\phi_{dd'}(\tau) \geq 0$ is the excitation kernel quantifying how an occurrence of disease $d'$ at time $s$ affects the intensity of disease $d$ at a later time $t = s + \tau$. The kernel $\phi_{dd'}$ captures the strength and temporal profile of Granger-causal excitation from $d'$ to $d$, with $\phi_{dd'} = 0$ implying no Granger-causal relationship (no excitation).

\subsection*{1.3\quad Granger causality for point processes}
Under the Granger-causality definition for point processes~\cite{S1}, a non-zero kernel from $d'$ to $d$ indicates that the history of~$d'$ carries information about future events of~$d$ beyond what the histories of all other processes provide. Formally, given a Hawkes process with conditional intensity as defined in equation~\eqref{eq:intensity} and Granger
causality graph $G$, disease $d'$ does \textit{not} Granger-cause $d$ if and only if $\phi_{dd'}(t) = 0 ~\forall t$.

\subsection*{1.4\quad Kernel parameterisation with Gaussian basis functions}

Each excitation kernel is parameterised as a weighted sum of $L$ fixed Gaussian basis functions:
\begin{equation}
\phi_{dd'}(\tau) = \sum_{l=1}^{L} a_{dd'l}\, g_l(\tau), \qquad g_l(\tau) = \frac{1}{\sqrt{2\pi}\,w}\exp\!\left(-\frac{(\tau - c_l)^2}{2w^2}\right),
\label{eq:kernel}
\end{equation}
with landmarks $c_1 < c_2 < \cdots < c_L$ and shared bandwidth $w > 0$. The coefficients $a_{dd'l} \geq 0$ must be non-negative to ensure purely excitatory kernels and quantify the contribution of each basis function. Estimation reduces to learning the coefficient tensor $\mathbf{A} = [a_{dd'l}] \in \mathbb{R}_{\geq 0}^{D \times D \times L}$. 

The choice of landmarks and bandwidth critically determines the model's ability to capture disease interactions at varying timescales. We used $L = 10$ landmarks and bandwidth $w = 12$ months. 
Informed by clinical knowledge of cardiometabolic disease timecourses, we employed a multi-scale landmark strategy with landmarks distributed as follows: 40\% (4 landmarks) concentrated in the short-term range $[0, 12]$ months to capture acute events and immediate sequelae; 30\% (3 landmarks) logarithmically spaced in the medium-term range $(12, 60]$ months to represent subacute and early chronic effects; and 30\% (3 landmarks) logarithmically spaced in the long-term range $(60, 120]$ months to capture delayed, cumulative disease interactions.

\subsection*{1.5\quad SGL Log-likelihood estimation}

The log-likelihood of the Hawkes process over $N$ independent sequences is:
\begin{equation}
\ell(\boldsymbol{\mu}, \mathbf{A}) = \sum_{p=1}^{N} \left[ \sum_{i=1}^{M_p} \log \lambda_{d_i^p}(t_i^p) - \sum_{d=1}^{D} \int_0^{T_p} \lambda_d(t)\, dt \right].
\label{eq:loglik}
\end{equation}

Parameters are estimated by penalised maximum likelihood (MLE) with sparse-group lasso (SGL) regularisation~\cite{S2}:
\begin{equation}
\hat{\Theta} = \arg\min_{\boldsymbol{\mu} \geq 0,\, \mathbf{A} \geq 0} \left[ -\ell(\boldsymbol{\mu}, \mathbf{A}) + \alpha_S \sum_{d,d',l} |a_{dd'l}| + \alpha_{GS} \sum_{d,d'} \|\mathbf{a}_{dd'}\|_2 \right],
\label{eq:sgl}
\end{equation}
where $\mathbf{a}_{dd'} = (a_{dd'1}, \ldots, a_{dd'L})^\top$ is the coefficient vector for the $(d' \to d)$ edge. The L1 penalty ($\alpha_S$) drives individual basis coefficients to zero within retained edges; the L2 group penalty ($\alpha_{GS}$) drives entire $\mathbf{a}_{dd'}$ vectors to zero, implementing edge-level selection. The composite penalty is jointly convex and separable in the pair index $(d, d')$.

\subsection*{1.6\quad Hyperparameter selection}
Regularisation parameters $(\alpha_S, \alpha_{GS})$ were selected by grid search over the 20 combinations obtained from $\alpha_S \in \{1,10,50,100\}$ and $\alpha_{GS} \in \{1,10,50,100,250\}$. The primary Danish cohort was partitioned into a training set (70\%) and a test set (30\%). The model was estimated on the training set for each hyperparameter combination; the combination minimising the Bayesian Information Criterion (BIC)
\begin{equation}
\mathrm{BIC} = -2\ell(\hat{\Theta}) + k \log N,
\end{equation}
evaluated on the held-out test set was selected. In the formula $k$ is the number of model parameters, $k = D + D^2 L$ (8,439 for $D = 29$ and $L = 10$), and $N$ the total number of events in the held-out set. The optimal hyperparameters were then applied in a final model estimated on the complete primary Danish cohort to maximise statistical power. Optimal values were $\alpha_S = 100$ and $\alpha_{GS} = 50$ The same hyperparameters were applied without re-tuning to all subsequent analyses (risk-factor-adjusted, extended cohort, UK~Biobank replication), to allow direct comparison of inferred network structures. Full grid-search results are provided in Table~\ref{stab:grid-search}.

\subsection*{1.7\quad Network comparison}
\paragraph{Element-wise difference matrix.}
For any two estimated CMD-to-CMD network matrices $G_A$ and $G_B$ (both $29 \times 29$, extracted as submatrices where relevant from larger estimated networks), the element-wise difference is computed as:
\begin{equation}
\Delta[d', d] = G_B[d', d] - G_A[d', d], \qquad d, d' \in \{1,\ldots,29\}.
\label{eq:delta}
\end{equation}
This quantity was computed for three pairwise comparisons: baseline versus risk-factor-adjusted (primary Danish cohort), primary versus extended cohort (risk-factor-adjusted), and men versus women (sex-stratified baseline). Pairs with $|\Delta[d',d]| > q_{0.95}(|\Delta|)$, where $q_{0.95}$ denotes the empirical 95th percentile of the non-zero absolute differences, were classified as substantially altered. A Wilcoxon signed-rank test on all 841 differences assessed whether the overall pattern of change was systematically directional.

\paragraph{Shared risk-factor attribution score.}
Let $\phi_{dr}$ denote the integrated excitation kernel strength (edge weight) from risk factor $r$ to disease $d$. For each disease pair $(d' \to d)$ and each risk factor $r \in \{1,\ldots,D_\mathrm{risk}\}$:
\begin{equation}
\mathrm{RankScore}(r \mid d', d)
  = \frac{1}{2}\Bigl[
      \mathrm{rank}\!\bigl(-\phi_{dr}\bigr)
    + \mathrm{rank}\!\bigl(-\phi_{d'r}\bigr)
    \Bigr],
\label{eq:rank_score}
\end{equation}
where rank~1 denotes the risk factor with the largest integrated excitation strength. A low combined rank score identifies risk factors simultaneously exciting both $d'$ and $d$, the hallmark of a shared upstream risk factor (a candidate confounder). The minimum rank score across all risk factors, $\min_r \mathrm{RankScore}(r \mid d', d)$, served as the per-pair shared risk-factor-exposure summary. A Wilcoxon rank-sum test compared this summary between substantially altered and unaltered pairs.

\paragraph{Reproducibility metrics (cross-country comparison).}
Cross-population concordance was quantified by: (1) Pearson correlation of the 841-element vectorised edge-strength matrices; (2) the proportion of top-5\% edges by strength in the Danish network (42 edges) that also ranked in the top 5\% of the UK~Biobank network (overlap proportion; 27/42 = 64.3\%); and (3) the Jaccard index of the two top-5\% edge sets (42 edges each; 27/(42 + 42 $-$ 27) = 27/57 = 0.47):
\begin{equation}
J_{5\%} = \frac{|E^\mathrm{DK}_{5\%} \cap E^\mathrm{UKB}_{5\%}|}
               {|E^\mathrm{DK}_{5\%} \cup E^\mathrm{UKB}_{5\%}|}.
\end{equation}

\refstepcounter{section}\section*{Supplementary Note \thesection: Simulation study design and results}\label{supp:sim}

\paragraph*{2.1\quad Rationale and scope}

We conducted a two-stage simulation study to validate the MLE-SGL Hawkes process framework under conditions representative of clinical EHR data. Our simulation settings differed substantially from the original validation by~\cite{S2}, which examined neuroscience applications with few sequences ($N \sim 100$), many events per sequence ($\gg 500$), and highly sparse networks. Clinical EHR cohorts instead exhibit large numbers of individuals, few events per individual, and moderate-dimensional disease spaces, necessitating independent validation under these different conditions. We evaluated model performance at two dimensionalities matching the real analyses: $D = 29$ (CMD events only, corresponding to the primary Danish cohort analysis) and $D = 67$ (CMD and RISK events combined, corresponding to the risk-factor-adjusted analysis), both at $N = 500{,}000$ sequences. We additionally assessed the sensitivity of structural recovery to variation in true network sparsity using the $D = 29$ setting across three imposed sparsity levels.

\paragraph*{2.2\quad Simulation design}
Ground-truth Hawkes process parameters were chosen to generate short longitudinal event sequences representative of the scale and sparsity of the clinical EHR setting. Excitation matrices $\mathbf{A} \in \mathbb{R}^{D \times D \times L}$ were constructed by applying a binary sparsity mask $\mathbf{M} \in \{0,1\}^{D \times D}$ drawn elementwise with $M_{dd'} \sim \mathrm{Bernoulli}(1 - s)$, where $s$ is the target sparsity level. Weights were assigned with temporal decay across landmarks to encode the prior expectation that short-lag excitation dominates in cardiometabolic disease progression. The masked excitation matrix was then rescaled so that the spectral radius of the summed kernel $\sum_{l}\mathbf{A}_l$ was strictly less than one, ensuring process stationarity. Because the binary sparsity mask was sampled stochastically, the realised sparsity could differ slightly from the target value $s$.  Baseline intensities were calibrated to yield approximately 10 events per individual. Event sequences were generated using the Ogata thinning algorithm~\cite{S3} as implemented in the Hawkes-Process-Toolkit of~\cite{S2}. Each synthetic individual was assigned an observation window of $T = 480$~months, and sequence length was limited at $N_{\max} = 120$ events, matching the real analysis. Data were partitioned into training (60\%), validation (20\%), and test (20\%) sets.

\paragraph*{2.3\quad Model fitting and hyperparameter selection}
Regularisation parameters $(\alpha_S, \alpha_{GS})$ were selected by BIC-based grid search over the validation set in the primary configuration ($D = 29$, imposed sparsity 30\%), evaluating all combinations from $\alpha_S \in \{1, 10, 50, 100\}$ and $\alpha_{GS} \in \{1, 10, 50, 100, 250\}$ (20 combinations); the selected values ($\alpha_S = 100$, $\alpha_{GS} = 100$) were then used. The Alternating Direction Method of Multipliers (ADMM) optimiser used fixed settings: $\rho = 0.5$, 8 outer iterations, 5 inner iterations, convergence threshold $\epsilon = 10^{-5}$, applied identically to all configurations.

\paragraph*{2.4\quad Evaluation Metrics}
An edge $(d', d)$ was considered present in the estimated network if $\|\mathbf{a}_{dd'}\|_2 > 0$ after regularisation. Precision, recall, and F1-score were computed by comparing the estimated binary adjacency matrix to the ground-truth matrix across all $D^2$ directed edges:
\begin{equation}
  \mathrm{Precision} = \frac{\mathrm{TP}}{\mathrm{TP} + \mathrm{FP}},
  \qquad
  \mathrm{Recall} = \frac{\mathrm{TP}}{\mathrm{TP} + \mathrm{FN}},
  \qquad
  \mathrm{F1} = \frac{2 \cdot \mathrm{Precision} \cdot \mathrm{Recall}}
                     {\mathrm{Precision} + \mathrm{Recall}}.
\end{equation}
Learned sparsity (proportion of zero edges in the estimated network) was compared to true sparsity to assess regularisation calibration. Relative errors in baseline intensities and excitation kernels were computed as:
\begin{equation}
  e_\mu = \frac{\|\hat{\boldsymbol{\mu}} - \boldsymbol{\mu}^*\|_2}
               {\|\boldsymbol{\mu}^*\|_2},
  \qquad
  e_\Phi = \frac{1}{D^2}\,\frac{\|\hat{\boldsymbol{\Phi}} - \boldsymbol{\Phi}^*\|_F}
                {\|\boldsymbol{\Phi}^*\|_F},
\end{equation}
where $\boldsymbol{\mu}^*$ and $\boldsymbol{\Phi}^*$ denote ground-truth parameters, $\boldsymbol{\Phi}$ is the $D \times M \times D$ array of excitation kernel values $\phi_{dd'}(\tau)$ on the lag grid $\tau = 0, 1, \ldots, M-1$ months, normalised by the number of directed pairs $D^2$, and $\|\cdot\|_F$ is the Frobenius norm.

\subsection*{2.5\quad Results}
\paragraph{Primary validation}
At the dimensionality and sample size of the primary Danish cohort analysis, the model achieved high structural recovery and accurate parameter estimation (Table~\ref{tab:sim-primary}). Simulated sequences had a mean of 11.8 events per individual (SD 3.5), closely matching the calibration target. The model recovered the ground-truth network with precision 1.00 and recall 0.75 (F1 0.86), indicating that all reported edges were true positives and that the principal source of error was a conservative tendency to miss a proportion of true edges at this sparsity level. Relative errors in baseline intensities ($e_\mu = 0.033$) and excitation kernels ($e_\Phi = 0.0004$) were low, confirming accurate parameter recovery for retained edges. 
\paragraph{Validation at expanded dimensionality}
Increasing the number of event types to 67, corresponding to the joint CMD and RISK event space of the risk-factor-adjusted analysis, produced a modest reduction in structural recovery (F1 0.83 vs 0.86 at $D = 29$), with precision remaining high at 0.96. Excitation kernel errors were extremely low ($e_\Phi = 0.0001$), and the overall pattern of conservative edge selection was preserved. These results confirm that the framework scales adequately to the higher-dimensional setting without material degradation in structural recovery.

\paragraph{Sensitivity to network sparsity}
Structural recovery was evaluated across three imposed sparsity levels to assess robustness to variation in true network density (Table~\ref{tab:sim-sparsity}). F1-scores ranged from 0.86 to 0.93 across sparsity levels, indicating consistently strong recovery.
Precision remained high across all sparsity settings, whereas recall decreased with decreasing sparsity. The highest recall was observed in the sparsest effective network, suggesting that stronger sparsity improves edge recovery by reducing false interactions. As the network became denser, recall declined and learned sparsity increasingly exceeded the true sparsity, consistent with conservative edge selection under the group-lasso penalty. Parameter errors remained small throughout, although they increased modestly in denser settings.

\clearpage
\section*{References}\label{supp:references}
\begingroup\renewcommand{\refname}{}\renewcommand{\theenumiv}{S\arabic{enumiv}}\endgroup

\end{document}